\documentclass[lettersize,journal]{IEEEtran}
\usepackage{amsmath,amsfonts}
\usepackage{algorithmic}
\usepackage{algorithm}
\usepackage{lmodern}
\usepackage{array}
\usepackage[caption=false,font=footnotesize,labelfont=rm,textfont=rm]{subfig}
\usepackage{textcomp}
\usepackage{stfloats}
\usepackage{setspace}
\usepackage{url}
\usepackage{verbatim}
\usepackage{graphicx}
\usepackage{cite}
\usepackage{stfloats}
\usepackage{amsthm,amsmath,amssymb}
\usepackage{mathrsfs}
\usepackage{booktabs}
\usepackage{arydshln}
\usepackage{threeparttable}
\usepackage{multirow}
\usepackage{makecell}
\usepackage{float}
\usepackage{color}
\usepackage{siunitx}
\usepackage[mathscr]{euscript}
\usepackage{soul}
\usepackage{esvect}
\usepackage{pifont}

\begin{document}

\title{Imaging Interval Selection and Adaptive Autofocus for Spaceborne Distributed ISAR under Dynamic Geometry and Unsynchronized Clocks}

\author{Bangjie Zhang,~\IEEEmembership{Member,~IEEE}, Liam Y. Daniel,  Marco Martorella,~\IEEEmembership{Fellow,~IEEE}, Marina S. Gashinova

\thanks{This work was supported by the Engineering and Physical Sciences Research Council (EPSRC) U.K. through the SBISAR Project under Grant EP/Y022092/1.  (\textit{Corresponding author: Bangjie Zhang.})}
\thanks{Bangjie Zhang, Liam Y. Daniel, Marco Martorella, and Marina S. Gashinova are with the Department of Electronic, Electrical and Systems Engineering, University of Birmingham, B15 2TT Birmingham, U.K. (e-mail: b.zhang.6@bham.ac.uk).}
}

\markboth{IEEE TRANSACTIONS ON ,~Vol.~xx, No.~x, xxxx~2026}
{Spaceborne Bistatic ISAR: Imaging Interval Selection and Adaptive Autofocus}


\maketitle

\begin{abstract}
Distributed spaceborne radar sensing offers new opportunities for high-resolution imaging of resident space objects (RSOs) in support of space domain awareness (SDA). Within distributed spaceborne sensing systems, bistatic inverse synthetic aperture radar (ISAR) provides a natural architecture for coherent imaging, with transmitting and receiving functions implemented on separate satellites. However, the simultaneous orbital motion of the transmitter, receiver, and target leads to a time-varying bistatic geometry, while independent onboard oscillators introduce synchronization errors that affect coherent image formation. This paper proposes a framework combining imaging interval selection and adaptive autofocus to achieve high-resolution bistatic ISAR imaging of RSOs in the presence of synchronization errors. A bistatic signal model is first established to describe the evolution of the geometric phase induced by variations in the bistatic angle and bisector line of sight. Differential oscillator phase noise is further analyzed at different time scales to establish the validity conditions of the adopted phase model. Based on these analyses, candidate imaging intervals are selected by jointly considering resolution requirements, geometric-model accuracy, and oscillator phase conditions, retaining not only intervals suitable for direct imaging but also those for which autofocus remains feasible. For intervals requiring phase compensation, a two-stage autofocus method is developed, combining nonparametric common-phase estimation with subsequent joint estimation of the residual common quadratic phase error and the spatially variant quadratic phase error. Numerical simulations based on representative orbital configurations and a sub-THz oscillator model are used to demonstrate the imaging interval constraints and improved focusing performance, particularly for extended coherent processing intervals. Laboratory experiments with independent clock references validate the effectiveness of the proposed autofocus approach under coherence degradation.

\end{abstract}

\begin{IEEEkeywords}
Spaceborne inverse synthetic aperture radar (ISAR), space domain awareness (SDA), distributed radar, bistatic ISAR, imaging interval selection, oscillator phase noise, autofocus.
\end{IEEEkeywords}

\section{Introduction}

The rapid growth of small satellites and large constellations has increased the population of resident space objects (RSOs), raising the demand for space domain awareness (SDA)~\cite{esa2026environment}. Effective SDA requires monitoring and assessing not only the orbital states of RSOs but also their physical condition and operational status. At the same time, the increasing number and spatial distribution of satellites provide new opportunities for spaceborne sensing. These platforms provide diverse observation geometries and increased observation opportunities, facilitating distributed and cooperative space sensing~\cite{sda2024tracking,gao2026tracking,dod2025goldendome} and supporting cooperative SDA (CoSDA), where multiple satellites contribute complementary information on observed RSOs~\cite{jones2026cosda}.

Inverse synthetic aperture radar (ISAR) exploits variations in the observation aspect to provide high-resolution images of RSOs, enabling structural assessment and anomaly detection~\cite{ref_sbisar}. Bistatic ISAR~\cite{martorella2007bistatic}, employing separate transmitting (Tx) and receiving (Rx) satellites, represents a fundamental building block of distributed spaceborne radar sensing. The spatial separation of the radar platforms provides diversity in illumination and observation geometries, but introduces challenges arising from their relative motion and the use of independent onboard clocks.

The imaging geometry and motion compensation of bistatic ISAR have been extensively investigated. Previous studies have addressed bistatic image formation and geometric distortion~\cite{martorella2007bistatic,jiang2016distortion,cataldo2018superresolution}, as well as imaging and cross-range scaling of maneuvering targets under nonuniform or complex motion~\cite{kang2019nonuniform,kang2018compressive}. Various approaches have also been developed to compensate for high-order and spatially variant phase errors~\cite{ding2022joint,ding2025integration,wang2026high,zhang2015high,xing2026unified}. These studies have mainly focused on the effects of target motion on bistatic ISAR imaging. In a spaceborne configuration, however, the orbital motion of the transmitter, receiver, and target must be considered simultaneously. The resulting changes in both Tx and Rx lines of sight (LOSs) lead to a time-varying bistatic angle and equivalent (bisector) observation aspect, introducing additional complexity into the geometric phase history. Moreover, the available angular aperture and the resulting phase errors depend on both the observation time and the coherent processing interval (CPI). While extending the CPI generally improves cross-range resolution, it may also increase nonlinear and spatially variant phase errors. These characteristics require a more detailed assessment of the imaging geometry when selecting suitable observation intervals and designing motion compensation methods.

A further challenge arises from the independent clocks and local oscillators (LOs) employed by the spatially separated transmitter and receiver. The resulting timing and frequency offsets, together with differential oscillator phase noise, can affect the phase coherence required for bistatic ISAR imaging. The effects of oscillator instability on coherent processing and image quality have been extensively studied in bistatic and multistatic SAR~\cite{krieger2006oscillator,loria2023phase}. To address inter-platform synchronization, previous studies have investigated dedicated synchronization links and their application to spaceborne bistatic SAR systems~\cite{younis2006synchronization,breit2011bistatic}. Other approaches have focused on signal-based synchronization and calibration~\cite{lopezdekker2008synchronization,rodriguezcassola2014calibration,hong2016synchronization,hochberg2026synchronization}, GPS/GNSS-based synchronization~\cite{wang2009gps,rodriguessilva2024gnss,rodriguessilva2025gnss}, and remote carrier synchronization for distributed sensing~\cite{merlano2021synchronization}. A comprehensive review of phase synchronization techniques for spaceborne multistatic SAR is presented in~\cite{lin2024review}. In the context of ISAR, previous research has examined the impact of phase synchronization errors on bistatic imaging~\cite{martorella2011robustness} and of oscillator phase noise on spaceborne sub-THz imaging~\cite{bekar2025oscillator}. However, these studies do not directly establish how oscillator phase fluctuations should be modeled and assessed across the different time scales relevant to bistatic ISAR processing. In particular, phase variations over the chirp duration, the differential propagation delay across the target, and the synthetic aperture duration may have different effects on coherent image formation. A detailed analysis across these time scales is therefore required to assess the validity of the adopted phase model and to establish the requirements for imaging interval selection and phase compensation.

Imaging intervals must balance resolution requirements against geometric and oscillator-induced phase errors, which vary with observation time and CPI duration. However, even within these intervals, residual phase errors may cause substantial defocusing. In particular, oscillator-induced  phase fluctuations may not follow a low-order polynomial model~\cite{krieger2006oscillator}, while geometric phase errors can vary across scattering centers, making their compensation challenging. Adaptive autofocus is therefore required to compensate for residual phase errors and achieve adequate focusing quality. Conversely, the availability of autofocus allows imaging intervals with compensable phase errors to be retained as candidates, even when such errors exceed the tolerances for direct imaging.

To address these challenges, this paper makes the following main contributions:
\begin{enumerate}
\item A bistatic signal model incorporating the time-varying bistatic orbital geometry and the use of independent clocks at the Tx and Rx is established. Based on this model, geometric phase variations arising from changes in the bistatic angle and bisector LOS are characterized, and differential oscillator phase noise is evaluated across three characteristic time scales, namely the chirp duration, the differential propagation delay across the target, and the synthetic aperture duration.
\item Criteria for imaging interval selection are devised based on the resolution requirement, the validity of the geometric phase model, and the oscillator-induced phase errors, allowing intervals suitable for direct imaging or requiring autofocus compensation to be identified and retained.
\item A two-stage adaptive autofocus approach is designed, in which the common phase is first estimated by nonparametric minimum-entropy optimization, and the residual common and spatially variant quadratic phase errors resulting from geometry variations are then jointly estimated.
\end{enumerate}
The proposed approach is validated by numerical simulations and laboratory experiments. First, simulations based on representative orbital configurations and a sub-THz oscillator model are used to evaluate interval selection and autofocus. Then, laboratory experiments with independent clock references demonstrate coherence degradation and image quality improvement through autofocus.

The remainder of this paper is organized as follows. Section~\ref{sec:signal_model} presents the signal model and phase-error analysis. Section~\ref{sec:interval_selection} introduces the imaging interval selection method, followed by the autofocus framework in Section~\ref{sec:autofocus}. Section~\ref{sec:experiments} presents the experimental results, and Section~\ref{sec:conclusion} concludes the paper.

\section{Signal Modeling for Bistatic ISAR with Synchronization Errors}
\label{sec:signal_model}
\begin{figure}[htbp]
	\centering
	\subfloat[]{
		\centering
		\includegraphics[width=0.45\textwidth]{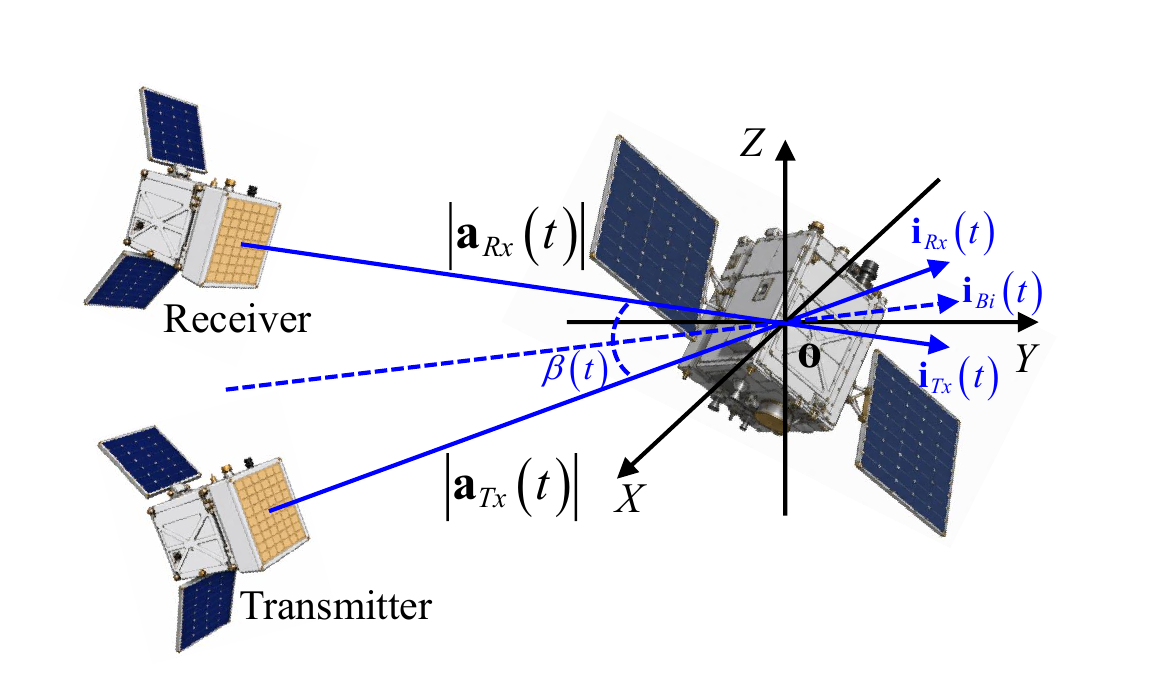}
	}\\
	\subfloat[]{
		\centering
		\includegraphics[width=0.45\textwidth]{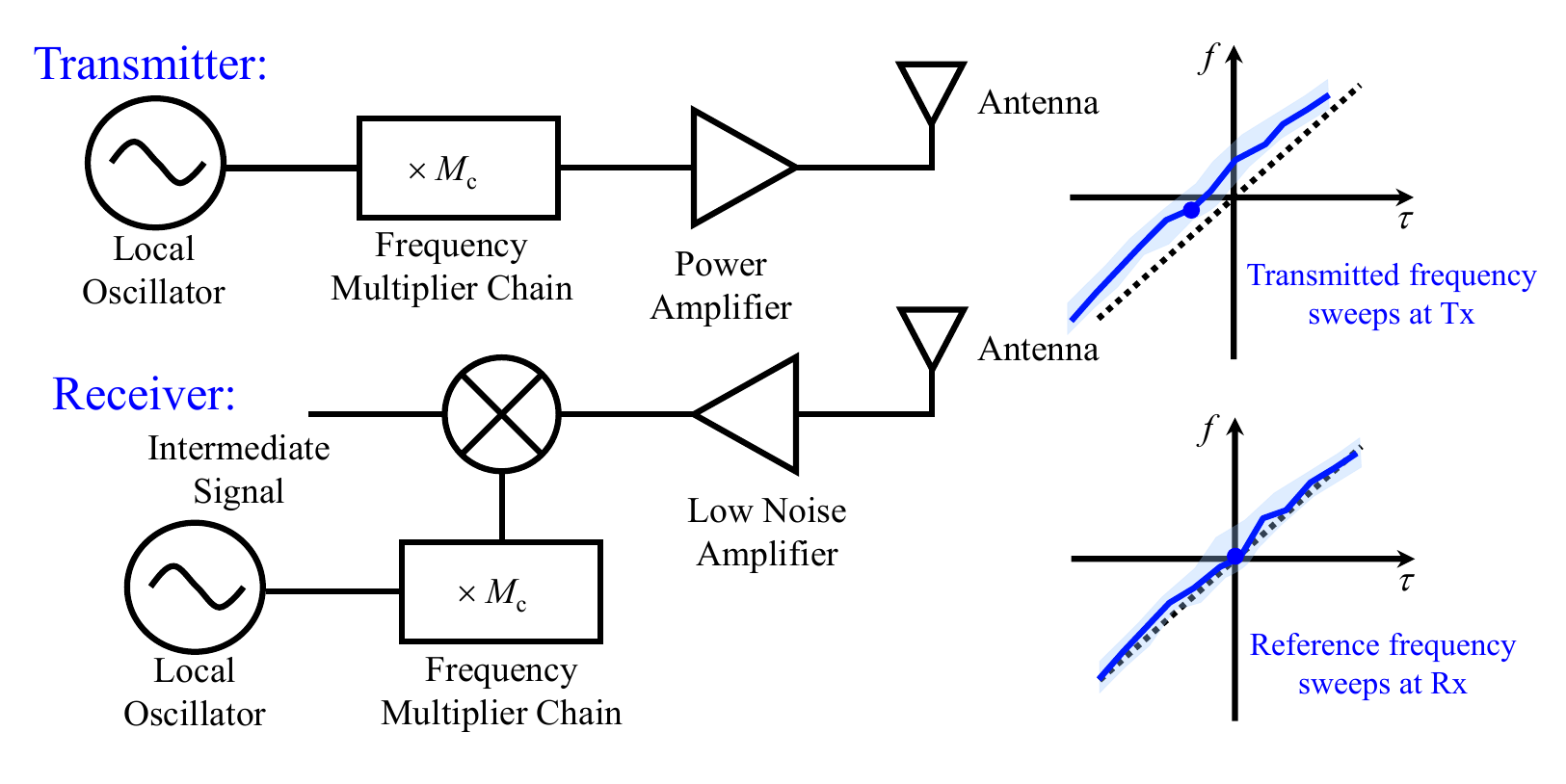}
	}
	\caption{Bistatic ISAR configuration. (a) Imaging geometry. (b) Transceiver architecture.}
	\label{fig:bistatic configuration}
\end{figure}

The spaceborne bistatic configuration is shown in Fig.~\ref{fig:bistatic configuration}(a). The Tx and Rx are mounted on individual satellites, forming a bistatic configuration with bistatic angle $\beta$. Fig.~\ref{fig:bistatic configuration}(b) shows the bistatic radio-frequency (RF) architecture, where the Tx waveform generator and Rx reference generator use their own independent LOs to generate linear frequency-modulated (LFM) signals. The RF chains include frequency multipliers with multiplication factor $M_c$. 

Independent Tx and Rx sources introduce synchronization errors, including a timing offset, a carrier-frequency offset, and differential oscillator phase noise. Taking the Rx fast time $\tau$ as the reference, the corresponding Tx fast-time sample is $\tau+\Delta\tau_s$, where $\Delta\tau_s$ is the time offset. The Tx and Rx carrier frequencies and their difference are denoted as $f_{Tx}$, $f_c$, and $\Delta f = f_{Tx}-f_c$, respectively. The frequency offset may arise from temperature-dependent drift and static frequency calibration errors. The oscillator phase-noise processes are denoted by $\varphi_{Tx}(t)$ and $\varphi_{Rx}(t)$, respectively. Their temporal and spatial characteristics are examined later in this section. At the Tx, the transmitted waveform can be expressed as
\begin{equation}
	\label{transmitted_waveform}
	\begin{aligned}
	s_{Tx}(\tau,t)
	&=
	\text{rect}\left[\frac{\tau+\Delta\tau_s}{T_p}\right] \exp \Bigl[ j2\pi f_{Tx}
	\left(t+\Delta\tau_s\right) \\
	&\qquad
	+ j \pi \gamma \left(\tau+\Delta\tau_s\right)^2
	+ j\varphi_{Tx} (\Delta\tau_s+t) \Bigr],
	\end{aligned}
\end{equation}
where $T_p$ is the chirp duration and $\gamma$ is the chirp rate. At the Rx, the reference waveform for de-chirping can be expressed as
\begin{equation}
	\label{reference_waveform}
	s_{Rx}(\tau,t)= \text{rect}\left[\frac{\tau}{T_p}\right] \times \exp \Bigl[j2\pi f_c	t   + j \pi \gamma \tau^2 + j\varphi_{Rx} (t) \Bigr].
\end{equation}

Denoting a scattering center within the extended target by $\mathbf{p}=[p_x;p_y;p_z]$ at the bistatic slant range $\widetilde{R}_{\mathbf{p}}(t)$, the beat signal at the Rx can be found by mixing the propagation-delayed transmit signal $s_{Tx}(\tau-\widetilde{R}_{\mathbf{p}}(t)/c,t-\widetilde{R}_{\mathbf{p}}(t)/c)$ with the reference signal $s_{Rx}(\tau,t)$ and removing the residual video phase (RVP):
\begin{equation}
	\label{echo_model}
	\begin{aligned}
	&	s_{echo}  (\tau,t) = \int  \text{rect}\left[
		\frac{\tau-\Delta \tau_{\mathbf{p},e}(t)}{T_p}
		\right] \exp\left[j\phi_{geom,\mathbf{p}}(\tau,t) \right]\\
		&  	\qquad	\sigma(\mathbf{p}) \exp\left[j\phi_{\Delta f}(t) \right]
		\exp \left[j  \phi_{pn,\mathbf{p}}(t)  \right] d \mathbf{p}	,	
	\end{aligned}
\end{equation}
where $c$ is the speed of light, $\sigma(\mathbf{p})\in\mathbb{C}$ is the complex scattering coefficient of scattering center $\mathbf{p}$, $\Delta \tau_{\mathbf{p},e}(t)$ is the equivalent delay jointly determined by the propagation delay and the time offset:
\begin{equation}
	\label{define_timing_offset}
	\Delta \tau_{\mathbf{p},e}(t)	=	\frac{\widetilde{R}_{\mathbf{p}}(t)}{c}	-	\Delta\tau_s ,
\end{equation}
$\phi_{geom,\mathbf{p}}(\tau,t)$ is the geometric phase term defined as
\begin{equation}
	\label{define_geometric_phase}
	\phi_{geom,\mathbf{p}} (\tau,t)
	=	-2 \pi  ( f_{Tx}+ \gamma \tau) 	\Delta \tau_{\mathbf{p},e}(t) ,
\end{equation}
$\phi_{\Delta f}(t)$ is the frequency-offset phase,
\begin{equation}
	\label{define_frequency_offset_phase}
	\phi_{\Delta f}(t)	=	2\pi	\Delta f t,
\end{equation}
and $\phi_{pn,\mathbf{p}}(t)$ is the stochastic differential LO phase-noise term,
\begin{equation}
	\label{define_differential_phase_noise}
	\phi_{pn,\mathbf{p}} (t) =  \varphi_{Tx}(t-\Delta \tau_{\mathbf{p},e}(t))  -\varphi_{Rx}(t).
\end{equation}
The geometric phase and the phase-noise term are analyzed in Sections~\ref{subsec:range_decomposition} and~\ref{subsec:three_time_scales}, respectively.

\subsection{Bistatic Range Decomposition and Approximation}
\label{subsec:range_decomposition}
In the target-fixed reference system with the target center $\mathbf{o}=[0;0;0]$ as the origin, the coordinate vectors of Tx and Rx are denoted by $\mathbf{a}_{Tx}(t)$ and $\mathbf{a}_{Rx}(t)$, respectively (Fig.~\ref{fig:bistatic configuration}(a)). Let $t_m$ denote the center time of the $m$-th chirp, so that $t=t_m+\tau$. The bistatic range of point $\mathbf{p}$ can then be presented by two components:
\begin{equation}
	\label{range_expression_decomposed}
		\widetilde{R}_{\mathbf{p}}(t)   \approx R_{\mathbf{o}}(t)+ R_{\mathbf{p}}(t_m)
\end{equation}
where $R_{\mathbf{o}}(t)=\vert \mathbf{a}_{Tx}(t)\vert+\vert \mathbf{a}_{Rx}(t)\vert$ is the translational part, and $R_{\mathbf{p}}(t_m)=\mathbf{i}_{Tx}(t_m)\cdot\mathbf{p}+\mathbf{i}_{Rx}(t_m)\cdot\mathbf{p}$ is the rotational part, with $\mathbf{i}_{Tx}(t_m)=-\mathbf{a}_{Tx}(t_m)/\vert\mathbf{a}_{Tx}(t_m)\vert$ and $\mathbf{i}_{Rx}(t_m)=-\mathbf{a}_{Rx}(t_m)/\vert\mathbf{a}_{Rx}(t_m)\vert$ denoting the Tx and Rx LOSs, respectively.

Substituting \eqref{range_expression_decomposed} into \eqref{define_geometric_phase}, the raw geometric phase can also be decomposed as
\begin{equation}
	\label{raw_geometric_phase_decomposition}
	\phi_{geom,\mathbf{p}}(\tau,t)
	=	\phi_{trans}(\tau,t) + \phi_{rot,\mathbf{p}}(\tau,t_m),
\end{equation}
where 
\begin{equation}
	\label{geometric_trans}
	\phi_{trans}(\tau,t)=-2 \pi  ( f_{Tx}+\gamma \tau) \left( \frac{R_{\mathbf{o}}(t)}{c} -\Delta \tau_s \right)
\end{equation}
is the translational geometric phase together with the time-offset-induced component,
\begin{equation}
	\label{geometric_rot}
	\phi_{rot,\mathbf{p}}(\tau,t_m) = -	2\pi\frac{f_{Tx}+\gamma\tau}{c}R_{\mathbf{p}}(t_m)
\end{equation}
is the rotational geometric phase.

The following derivation focuses on the approximation of the rotational geometric phase, which yields a low-order polynomial phase model for interval assessment and autofocus. Its validity is assessed against the exact range history in Section~\ref{subsec:orbit_constraints}. The bistatic range $R_{\mathbf{p}}(t_m)$ in \eqref{range_expression_decomposed} can be equivalently expressed using the bisector LOS as
\begin{equation}
	\label{define_rotation_part_bistatic_approx}
	R_{\mathbf{p}}(t_m) \approx 2 K(t_m)  \mathbf{i}_{Bi}(t_m) \cdot \mathbf{p}
\end{equation}
where $K(t_m)$ is the bistatic scaling factor,  $\beta(t_m)$  is the bistatic angle, and $\mathbf{i}_{Bi}(t_m)$ is the bistatic bisector LOS. These quantities are defined as
\begin{equation}
	\label{bistatic_angle}
	\begin{aligned}
		&	K(t_m) =  \left|  \frac{ \mathbf{i}_{Tx}(t_m)+ \mathbf{i}_{Rx}(t_m)}{2}   \right|   = \cos\frac{\beta(t_m)}{2} \\
		&   \beta(t_m) = \arccos \left( \mathbf{i}_{Tx}(t_m) \cdot \mathbf{i}_{Rx}(t_m)  \right) \\	
		&  \mathbf{i}_{Bi}(t_m) = \frac{\mathbf{i}_{Tx}(t_m) + \mathbf{i}_{Rx}(t_m) }{\vert \mathbf{i}_{Tx}(t_m) + \mathbf{i}_{Rx}(t_m) \vert}
	\end{aligned}
\end{equation}

\begin{figure}[htbp]
	\centering
	\subfloat[\label{fig:equivalent_los_in_plane}]{%
		\includegraphics[width=0.45\columnwidth,trim=65bp 30bp 55bp 70bp,clip]{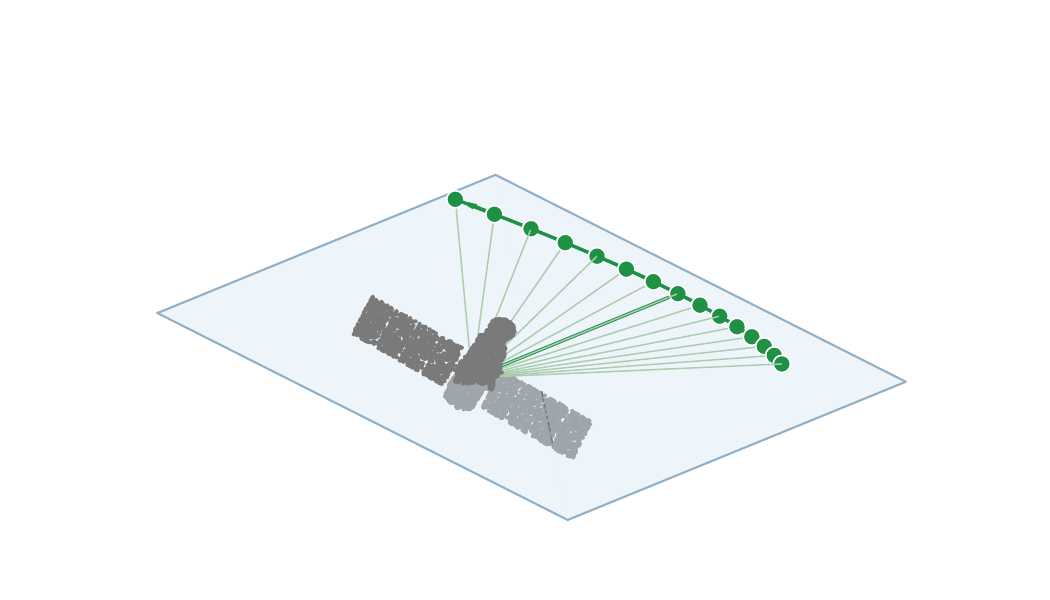}%
	}
	\subfloat[\label{fig:equivalent_los_out_of_plane}]{%
		\includegraphics[width=0.45\columnwidth,trim=65bp 30bp 55bp 70bp,clip]{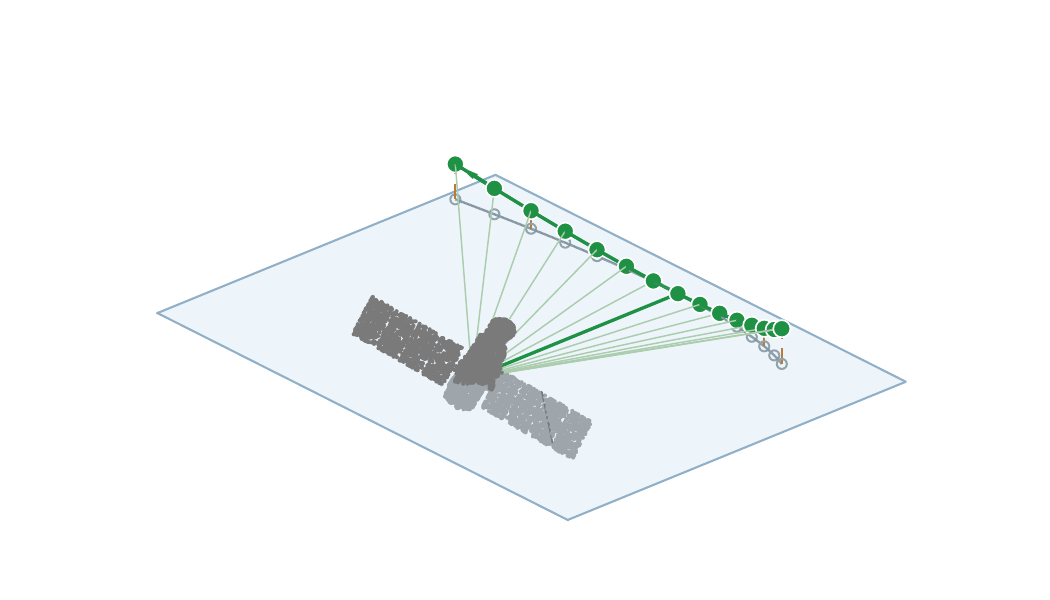}%
	}
	\caption{Bisector LOS variation relative to the IPP. (a) Nonuniform in-plane variation. (b) Nonuniform variation with an out-of-plane component. Green dots indicate the bisector LOS directions at equally spaced chirp times, and the shaded plane denotes the IPP.}
	\label{fig:equivalent_los_variation}
\end{figure}

In the spaceborne bistatic scenario, the highly dynamic motion of the Tx and Rx causes the variation of the bisector LOS during the CPI. The imaging projection plane (IPP), fixed over the CPI, is spanned by the bisector LOS at the CPI center and the direction of its linear variation. As illustrated in Fig.~\ref{fig:equivalent_los_variation}(a), the viewing angle can vary nonuniformly within this plane due to a time-varying angular rotation rate. The higher-order variation may also contain a component normal to the IPP, producing the out-of-plane fluctuation illustrated in Fig.~\ref{fig:equivalent_los_variation}(b). 

To characterize the resulting variation of the bisector LOS, the in-plane rotation angle $\theta(t_m)$ and the out-of-plane elevation angle $\psi(t_m)$ are introduced, and \eqref{define_rotation_part_bistatic_approx} is converted into
\begin{equation}
	\label{rotation_range_angle_form}
	\begin{aligned}
	R_{\mathbf{p}}(t_m)&	\approx	2K(t_m)\big[
	p_x\sin\theta(t_m)\cos\psi(t_m) \\
	&+	p_y\cos\theta(t_m)\cos\psi(t_m)+	p_z\sin\psi(t_m)\big].
	\end{aligned}
\end{equation}
Since sub-THz ISAR achieves high cross-range resolution with a small aspect-angle variation during the CPI, the trigonometric terms in \eqref{rotation_range_angle_form} can be approximated by the second-order Taylor expansion
\begin{equation}
	\label{small_angle_approximation}
	\begin{aligned}
	&\sin\theta(t_m)\approx\theta(t_m),	\quad
	\cos\theta(t_m)\approx1-\frac{\theta^2(t_m)}{2},\\
	&\sin\psi(t_m)\approx\psi(t_m),	\quad
	\cos\psi(t_m)\approx1-\frac{\psi^2(t_m)}{2}.
	\end{aligned}
\end{equation}
Accordingly, the rotational range term becomes
\begin{equation}
	\label{rotation_range_second_order_angle}
	\begin{aligned}
	R_{\mathbf{p}}(t_m)	\approx	2K(t_m)\big[
	& p_y	+	p_x\theta(t_m)	+	p_z\psi(t_m)\\
	&-	\frac{p_y}{2}\left(\theta^2(t_m)+\psi^2(t_m)\right)
	\big].
	\end{aligned}
\end{equation}

Over the CPI, the bistatic angle and the equivalent in-plane and out-of-plane angles can be approximated by low-order polynomials as
\begin{equation}
	\label{bistatic_angle_polynomial}
	\beta(t_m)	\approx	\beta_0+\beta_1 t_m+\beta_2 t_m^2,
\end{equation}
and
\begin{equation}
	\label{equivalent_rotation_polynomial}
	\begin{aligned}
		\theta(t_m)	&\approx	\omega_a t_m+\frac{1}{2}\alpha_a t_m^2,\\
		\psi(t_m)		&\approx	\frac{1}{2}\alpha_e t_m^2,
	\end{aligned}
\end{equation}
where $\omega_a$ denotes the in-plane angular velocity, while $\alpha_a$ and $\alpha_e$ denote the in-plane and out-of-plane angular accelerations. The bistatic scaling factor is then approximated as
\begin{equation}
	\label{K_polynomial}
	K(t_m)	\approx	K_0+K_1t_m+K_2t_m^2,
\end{equation}
where
\begin{equation}
	\label{K_coefficients}
	\begin{aligned}
		K_0 &= \cos\frac{\beta_0}{2},\\
		K_1 &= -\frac{\beta_1}{2}\sin\frac{\beta_0}{2},\\
		K_2 &= -\frac{\beta_2}{2}\sin\frac{\beta_0}{2}
		-\frac{\beta_1^2}{8}\cos\frac{\beta_0}{2}.
	\end{aligned}
\end{equation}
Substituting \eqref{equivalent_rotation_polynomial} and \eqref{K_polynomial} into \eqref{rotation_range_second_order_angle}, and retaining terms up to second order in slow time, the rotational range term can be expressed as
\begin{equation}
	\label{rotation_range_time_polynomial}
	R_{\mathbf{p}}(t_m)	\approx	2	\left(	\rho_{0,\mathbf{p}}	+	\rho_{1,\mathbf{p}}t_m	+	\rho_{2,\mathbf{p}}t_m^2\right),
\end{equation}
where
\begin{equation}
	\label{rho_coefficients}
	\begin{aligned}
		\rho_{0,\mathbf{p}}		&=		K_0p_y,\\
		\rho_{1,\mathbf{p}}		&=		K_0\omega_a p_x+	K_1p_y,\\
		\rho_{2,\mathbf{p}}
		&=		\left(K_1\omega_a+\frac{1}{2}K_0\alpha_a\right)p_x+\left(K_2-\frac{1}{2}K_0\omega_a^2\right)p_y\\
		&\quad	+	\frac{1}{2}K_0\alpha_e p_z.
	\end{aligned}
\end{equation}
The coefficients $\rho_{0,\mathbf{p}}$, $\rho_{1,\mathbf{p}}$, and $\rho_{2,\mathbf{p}}$ in \eqref{rho_coefficients} determine the range position, Doppler frequency, and quadratic geometric phase, respectively. The spatial variation of the quadratic coefficient arises from the time-varying bistatic angle and the in-plane and out-of-plane variations of the bisector LOS. The rotational geometric phase is finally modeled as
\begin{equation}
	\label{compensated_geometric_phase}
	\phi_{rot,\mathbf{p}}(\tau,t_m)
	=
	-4\pi \frac{ f_{Tx}+\gamma\tau}{c}
	\left(
	\rho_{0,\mathbf{p}}
	+
	\rho_{1,\mathbf{p}}t_m
	+
	\rho_{2,\mathbf{p}}t_m^2
	\right).
\end{equation}

\subsection{Differential Oscillator Phase Noise at Three Time Scales}
\label{subsec:three_time_scales}
The Tx and Rx LOs are statistically independent and, for simplicity, are modeled with identical phase-noise power spectral densities (PSDs), i.e., $S_{\varphi}(\nu)=S_{\varphi_{Tx}}(\nu)=S_{\varphi_{Rx}}(\nu)$, where $\nu$ denotes the frequency variable in the Fourier spectrum of the phase-noise process and is distinct from the frequency quantities used in the waveform model. The one-sided PSD of phase noise can be expressed as \cite{krieger2006oscillator}
\begin{equation}
	\label{PSD}	 
		S_{\varphi}(\nu)  \approx h_0 + \frac{h_{-1}}{\nu^1} + \frac{h_{-2}}{\nu^2} +  \frac{h_{-3}}{\nu^3}  + \frac{h_{-4}}{\nu^4}
\end{equation}
where $h_0$ to $h_{-4}$ denote the empirical coefficients in the composite power-law model, describing white phase noise, flicker phase noise, white frequency noise, frequency flicker noise and random-walk frequency noise, respectively. The PSD characterizes the distribution of phase fluctuations over $\nu$. The effect of the phase noise on ISAR imaging performance is examined at three time scales: the chirp duration, the differential propagation delay across the target, and the synthetic aperture duration. The first two determine the applicability of a common slow-time phase model while the third governs its evolution over the imaging interval.

\subsubsection{Intra-chirp Time Scale}
The chirp duration $T_p$ sets the time scale of phase variation within a pulse. For independent Tx and Rx LOs with the same PSD, and negligible propagation-delay change within a chirp, the differential phase increment over $T_p$ has variance
\begin{equation}
	\label{PN_intra_chirp_variance}
	\sigma^2_{\Delta \phi,T_p} = 8 \int_{0}^{\infty}	S_{\varphi}(\nu) \sin^2\left(\pi \nu T_p\right)d\nu .
\end{equation}
The variance of the phase increment between two fast-time instants separated by an arbitrary lag $u\leq T_p$ is obtained by replacing $T_p$ with $u$. The weighting $\sin^2(\pi\nu u)$ relates the intra-chirp variation to the spectral components on this time scale.

\subsubsection{Differential Propagation Delay Time Scale}
For a scattering center located at $\mathbf{p}$, the differential LO phase noise is given in \eqref{define_differential_phase_noise}. Accordingly, the difference between the differential phase noise of the echoes from $\mathbf{p}$ and from the rotation center $\mathbf{o}$ is defined as
\begin{equation}
	\label{PN_difference_target_extent}
	\begin{aligned}
	&\Delta \phi_{pn,\mathbf{po}}(t)
	=	\phi_{pn,\mathbf{p}}(t)-	\phi_{pn,\mathbf{o}}(t)\\
	&= \varphi_{Tx}(t-\Delta \tau_{\mathbf{p},e}(t)) -	\varphi_{Tx}(t-\Delta \tau_{\mathbf{o},e}(t)).
		\end{aligned}
\end{equation}
The Rx phase noise $\varphi_{Rx}(t)$ cancels, since at a given receive time it is identical for the echoes from all scattering centers.

By defining the differential propagation delay induced by target extent as
\begin{equation}
	\label{target_delay_spread}
	\Delta \tau_{\mathbf{po}}(t)=\frac{\widetilde{R}_{\mathbf{p}}(t)-\widetilde{R}_{\mathbf{o}}(t)}{c},
\end{equation}
the variance of \eqref{PN_difference_target_extent} can be expressed as
\begin{equation}
	\label{PN_delay_variance}
	\sigma^2_{\Delta \phi,\mathbf{po}} = 4 \int_{0}^{\infty}	S_{\varphi}(\nu) \sin^2\left[\pi \nu \Delta \tau_{\mathbf{po}}(t)	\right]	d\nu .
\end{equation}
Equation \eqref{PN_delay_variance} shows that the phase-noise difference across the target is governed by both the phase-noise PSD and the target-extent-induced delay. The factor $\sin^2(\pi \nu \Delta \tau_{\mathbf{po}})$ in \eqref{PN_delay_variance} acts as a weighting function. For spectral frequencies satisfying $\nu|\Delta \tau_{\mathbf{po}}| \ll 1$, it can be approximated by
\begin{equation}
	\label{sin_approximation}
	\sin^2\left(\pi \nu \Delta \tau_{\mathbf{po}}(t)\right)
	\approx
	\pi^2 \nu^2 \Delta \tau_{\mathbf{po}}^2(t).
\end{equation}
For a target with an extent on the order of \SI{10}{m}, the differential propagation delay is of the order of $10^{-7}$ s. This scale is set by the target extent and observation geometry, rather than the CPI duration. Equation~\eqref{PN_delay_variance}, therefore, quantifies the spatial phase variation associated with this delay.

\subsubsection{Synthetic-Aperture Time Scale}
When the intra-chirp and spatial variations are negligible, the differential phase noise can be represented by a common slow-time process $\phi_{pn}(t_m)$. These short-scale approximations do not imply negligible variation over the synthetic aperture. For a CPI of duration $T_{\mathrm{CPI}}$, the common phase is decomposed as
\begin{equation}
	\label{phase_noise_polynomial_decomposition}
	\phi_{pn}(t_m)
	=a_0+a_1t_m+a_2t_m^2+\epsilon_{pn}(t_m),
	\quad |t_m|\leq\frac{T_{\mathrm{CPI}}}{2},
\end{equation}
where $a_0$ is a common phase, $a_1$ represents the linear ramp, $a_2$ produces quadratic phase, and $\epsilon_{pn}(t_m)$ denotes the remaining higher-order fluctuation. Since the constant and linear terms do not cause defocusing, the quadratic term is the lowest-order defocusing component, and its level is used to bound the CPI duration. The term $\epsilon_{pn}(t_m)$ is not modeled explicitly, but will also be handled by the common-phase compensation step in Section~\ref{subsec:common_phase}.

The linear ramp combines with the frequency offset, leading to a Doppler offset. For practical frequency offsets, $2 \pi\vert \Delta f \vert T_p\ll 1$, so the intra-chirp phase change is negligible and the offset mainly produces a Doppler-frequency shift. The overall Doppler displacement can be expressed as
\begin{equation}
	\label{doppler_dispalcement}
	\Delta f_d = \Delta f + \frac{a_1}{2\pi}.
\end{equation}

The variance of the quadratic phase that causes defocusing is quantified in \cite{krieger2006oscillator}. For independent Tx and Rx LOs sharing the same one-sided PSD $S_{\varphi}(\nu)$, the variance of the quadratic coefficient is obtained as
\begin{equation}
	\label{quadratic_coefficient_variance_exact}
	\sigma_{a_2}^2
	=\frac{16}{T_{\mathrm{CPI}}^4}
	\int_{\nu_l}^{\nu_h}S_{\varphi}(\nu)
	W_2\!\left(\pi\nu T_{\mathrm{CPI}}\right)d\nu,
\end{equation}
where
\begin{equation}
	\label{quadratic_phase_weight}
	W_2(x)=\frac{225}{2x^6}
	\left[3x\cos x+(x^2-3)\sin x\right]^2.
\end{equation}
The magnitude of $\sigma_{a_2}$ will be evaluated for the representative oscillator in Section \ref{subsec:pll_spectrum}.

\section{Imaging Interval Selection}
\label{sec:interval_selection}
The error analysis in Section~\ref{sec:signal_model} shows that coherent image formation is affected by both the evolving bistatic geometry and the oscillator phase fluctuations. The imaging interval must be chosen to provide the required resolution while keeping model errors and uncompensated phase variations within their respective tolerances. Since these conditions depend on the relative trajectories and aperture duration, both the interval center and duration are assessed.

\begin{figure}[htbp]
	\centering
	\includegraphics[width=0.9\columnwidth]{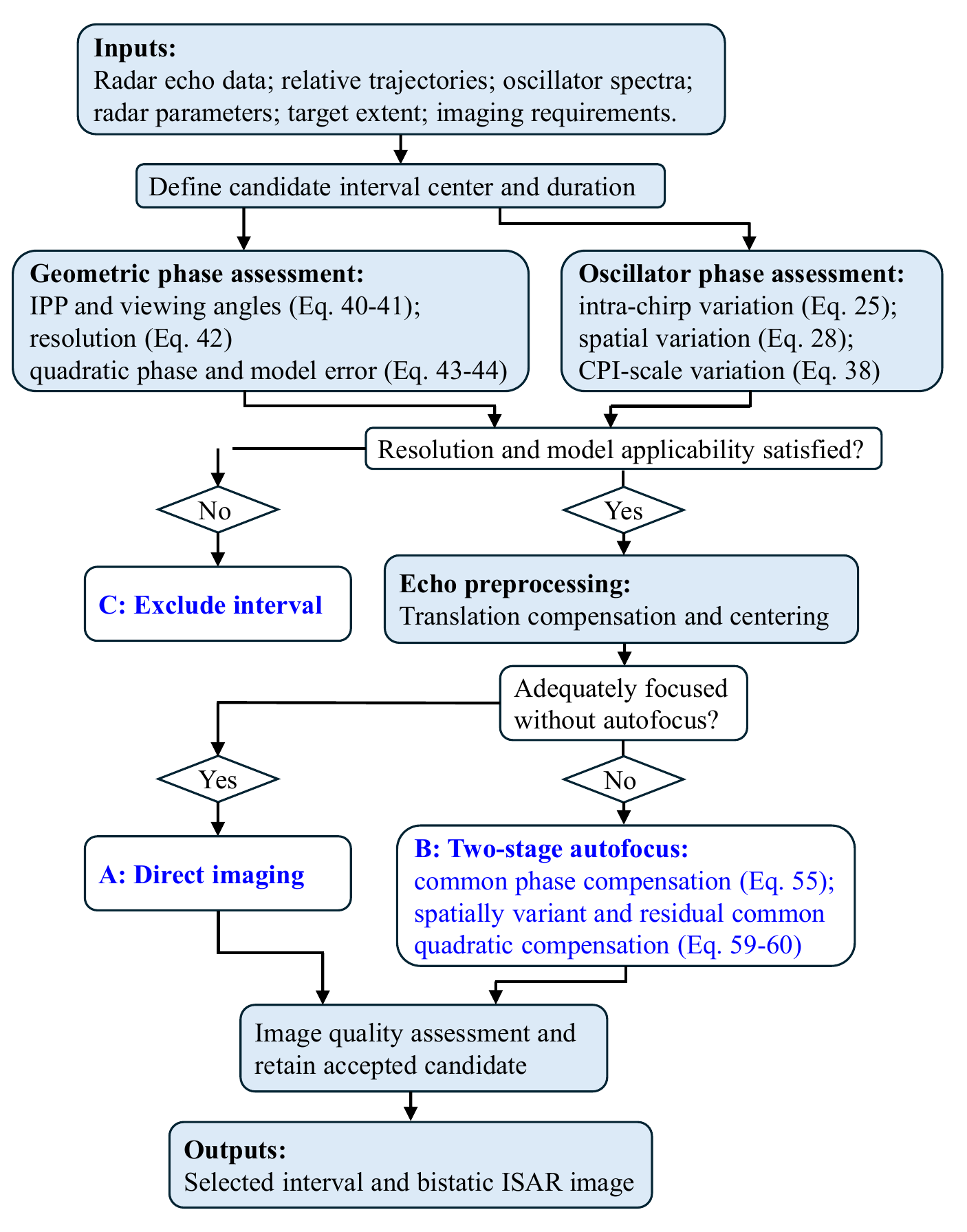}
	\caption{Imaging-interval assessment and processing workflow for bistatic ISAR. Candidate intervals are assessed using geometric and oscillator phase conditions, followed by direct imaging or adaptive autofocus and image-quality validation.}
	\label{fig:assessment_workflow}
\end{figure}

The assessment and processing workflow is summarized in Fig.~\ref{fig:assessment_workflow}. Oscillator phase conditions and CPI-scale fluctuations are evaluated together with orbit-derived aperture and geometric constraints. Intervals that fail the resolution requirements or the validity conditions of the adopted phase models are excluded. Retained intervals are processed by direct imaging or adaptive autofocus, with final acceptance determined by image quality.

\subsection{Oscillator Phase Assessment}
\label{subsec:oscillator_assessment}
The proposed method requires oscillator phase noise to be approximately invariant within each chirp and across the target extent, while it may vary from chirp to chirp. These two conditions correspond to the first two time scales in Section~\ref{sec:signal_model}. The spatial condition is
\begin{equation}
	\label{range_independent_condition}
	\sigma^2_{\Delta \phi,\mathbf{po}} \ll 1,
	\quad \forall \mathbf{p}.
\end{equation}
which gives
\begin{equation}
	\label{range_independent_PN}
	\phi_{pn,\mathbf{p}}(t)	\approx		\phi_{pn,\mathbf{o}}(t),  \quad \forall \mathbf{p},
\end{equation}
The intra-chirp condition requires the increment variance in \eqref{PN_intra_chirp_variance}, evaluated for lags $0\leq u\leq T_p$, to remain much smaller than $1\ \mathrm{rad}^2$. It gives
\begin{equation}
	\label{intra_chirp_PN}
	\phi_{pn,\mathbf{p}}(t)	\approx		\phi_{pn,\mathbf{p}}(t_m),  \quad \forall \vert t-t_m \vert \le \frac{T_p}{2}.
\end{equation}
Together, these conditions yield
\begin{equation}
	\label{final_PN_approx}
	\phi_{pn,\mathbf{p}}(t)	\approx		\phi_{pn}(t_m),\quad \forall \mathbf{p},  \quad \vert \tau \vert \le \frac{T_p}{2}.
\end{equation}
The variances are evaluated using the carrier-referred PSD over the available spectral band and the differential delays over the target extent. If either condition fails, the proposed method is not applicable.

Once these prerequisites hold, the synthetic aperture duration $T_{\mathrm{CPI}}$ is varied. For each duration, \eqref{quadratic_coefficient_variance_exact} gives the root-mean-square (RMS) quadratic phase at the CPI edge,
\begin{equation}
\label{interval_oscillator_excursion}
E_{pn,2}(T_{\mathrm{CPI}})=\left(\frac{T_{\mathrm{CPI}}}{2}\right)^2\sigma_{a_2}.
\end{equation}
This statistic identifies a spectrum-dependent focusing constraint, but does not bound each realization or account for all non-polynomial fluctuations.

\subsubsection{PLL-Based Sub-THz Source Example}
\label{subsec:pll_spectrum}
The spectral assessment is illustrated using a low-noise reference oscillator, a microwave phase-locked dielectric resonator oscillator (PLDRO), and a subsequent frequency multiplier. This example supplies the oscillator constraints for interval selection, while the final interval also depends on the orbit-derived aperture and geometric conditions. Following the phase-noise model for a phase-locked loop (PLL) in \cite{doerry2018phase}, the carrier-referred output PSD is
\begin{equation}
	\label{hybrid_PLL_output_PSD}
	\begin{aligned}
		S_{\phi,f_c}(\nu)
		=M_c^2\Bigg[{}&\left(\frac{f_{\mathrm{PLL}}}{f_{\mathrm{ref}}}\right)^2
		\left|H_{\mathrm{PLL}}(\nu)\right|^2S_{\phi,\mathrm{ref}}(\nu)\\
		&+\left|H_{\mathrm{PLL}}(\nu)\right|^2S_{\phi,\mathrm{res}}(\nu)\\
		&+\left|1-H_{\mathrm{PLL}}(\nu)\right|^2S_{\phi,V}(\nu)\Bigg],
	\end{aligned}
\end{equation}
where $H_{\mathrm{PLL}}(\nu)$ is the closed-loop reference transfer function, $S_{\phi,V}(\nu)$ is the phase-noise PSD of the free-running oscillator, and $S_{\phi,\mathrm{res}}(\nu)$ is the equivalent residual phase-noise PSD referred to the PLL output, with the scaling associated with the internal divider configuration absorbed into its definition. The multiplier coefficient is $M_c=f_c/f_{\mathrm{PLL}}$.

As an example, a low-noise reference oscillator, LNRClok \cite{safranLNRClok1500}, and a PLDRO \cite{polarisPLDRO} are considered here. The PSD referred to $f_c$ is constructed by combining the frequency-scaled LNRClok PSD in the close-in region with the frequency-scaled PLDRO output PSD in the far-out region. Since $H_{\mathrm{PLL}}(\nu)$, $S_{\phi,\mathrm{res}}(\nu)$, and $S_{\phi,V}(\nu)$ are not specified in the PLDRO datasheet, the two spectra are joined by a smooth interpolation over the transition region in Table~\ref{tab:pll_setup}. In practice, the residual phase noise in the transition region and additive phase noise from the frequency multiplier may lead to a higher practical PSD. The source parameters used in the following analysis are given in Table \ref{tab:pll_setup}.

\begin{table}[htbp]
	\centering
	\caption{Parameters of the Adopted PLL-Based Sub-THz Source.}
	\label{tab:pll_setup}
	\renewcommand\arraystretch{1.15}
	\footnotesize
	\begin{tabular}{@{}lll@{}}
		\hline
		\hline
		Parameter & Symbol & Value \\
		\hline
		Carrier frequency & $f_c$ & \SI{300}{GHz} \\
		PLDRO output frequency & $f_{\mathrm{PLL}}$ & \SI{10}{GHz} \\
		LNRClok frequency & $f_{\mathrm{ref}}$ & \SI{10}{MHz} \\
		Frequency multiplier coefficient & $M_c$ & 30 \\
		PSD transition region &  & \SI{100}{Hz}--\SI{1}{kHz} \\
		\hline
	\end{tabular}
\end{table}

The PSD of LNRClok follows the power-law model in \eqref{PSD}. The one-sided coefficient levels of $S_{\phi,\mathrm{ref}}(\nu)$ are listed in Table \ref{tab:LNRCLK_coefficients}. The phase-noise specification of the PLDRO  is listed in Table \ref{tab:microwave_source_PN}. The corresponding one-sided PSD is obtained from the specified single-sideband (SSB) phase noise as $S_{\phi,\mathrm{PLDRO}}(\nu)=2 \times 10^{L_{\mathrm{PLDRO}}(\nu)/10}\ \mathrm{rad}^2/\mathrm{Hz}$. 

\begin{table}[htbp]
	\centering
	\caption{Phase-Noise Specification of LNRClok-1500.}
	\label{tab:LNRCLK_coefficients}
	\footnotesize
	\setlength{\tabcolsep}{3.5pt}
	\renewcommand\arraystretch{1.15}
	\begin{tabular}{@{}lccccc@{}}
		\hline
		\hline
		Noise type & \makecell{White\\phase} & \makecell{Flicker\\phase} & \makecell{White\\frequency} & \makecell{Flicker\\frequency} & \makecell{Random-walk\\frequency}\\
		\hline
		Symbol & $h_0$ & $h_{-1}$ & $h_{-2}$ & $h_{-3}$ & $h_{-4}$\\
		Value (dB) & $-159.0$ & $-136.8$ & $-177.0$ & $-100.9$ & $-108.3$\\
	\hline
	\end{tabular}
\end{table}

\begin{table}[htbp]
	\centering
	\caption{Phase-Noise Specification of \SI{10}{GHz} PLDRO.}
	\label{tab:microwave_source_PN}
	\footnotesize
		\setlength{\tabcolsep}{4pt}
	\renewcommand\arraystretch{1.15}
	\begin{tabular}{@{}lccccc@{}}
		\hline
		\hline
		Offset frequency $\nu$ & \SI{100}{Hz} & \SI{1}{kHz} & \SI{10}{kHz} & \SI{100}{kHz} & \SI{1}{MHz}\\
		\hline
		$L_{\mathrm{PLDRO}}(\nu)$ (dBc/Hz) & $-87$ & $-107$ & $-113$ & $-117$ & $-132$\\
		\hline
	\end{tabular}
\end{table}

\begin{figure}[htbp]
	\centering
	\includegraphics[width=0.75\columnwidth]{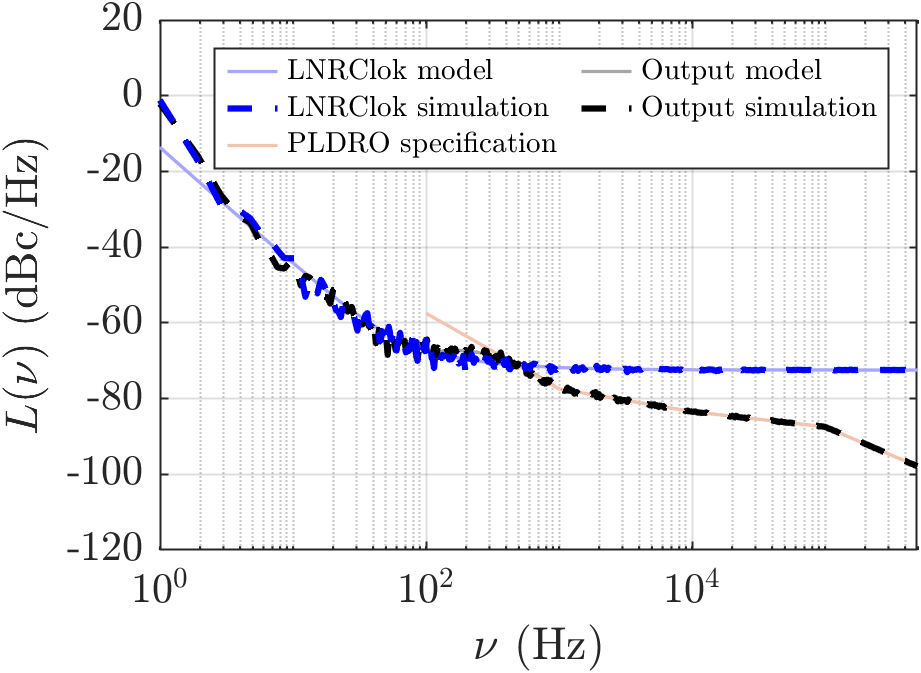}
	\caption{Theoretical PSD and simulated Welch estimates for the LNRClok and PLL output (referred to \SI{300}{GHz}).}
	\label{fig:hybrid_PLL_PSD_300GHz}
\end{figure}

The resulting theoretical and simulated PSDs are shown in Fig.~\ref{fig:hybrid_PLL_PSD_300GHz}.

In the following variance analysis, spectra over 0.2 Hz to 50 MHz are evaluated. Substituting the adopted PSD into \eqref{PN_delay_variance} and \eqref{PN_intra_chirp_variance}, a target extent of \SI{10}{m} gives $\sigma^2_{\Delta \phi,\mathbf{po}}=1.99\times10^{-4}\ \mathrm{rad}^2$, while a chirp duration of $T_p=\SI{100}{\micro s}$ gives $\sigma^2_{\Delta \phi,T_p}=5.18\times10^{-3}\ \mathrm{rad}^2$. Both variances are much smaller than 1, supporting the range-independent and intra-chirp-invariant approximations.

\begin{figure}[htbp]
	\centering
	\includegraphics[width=0.75\columnwidth]{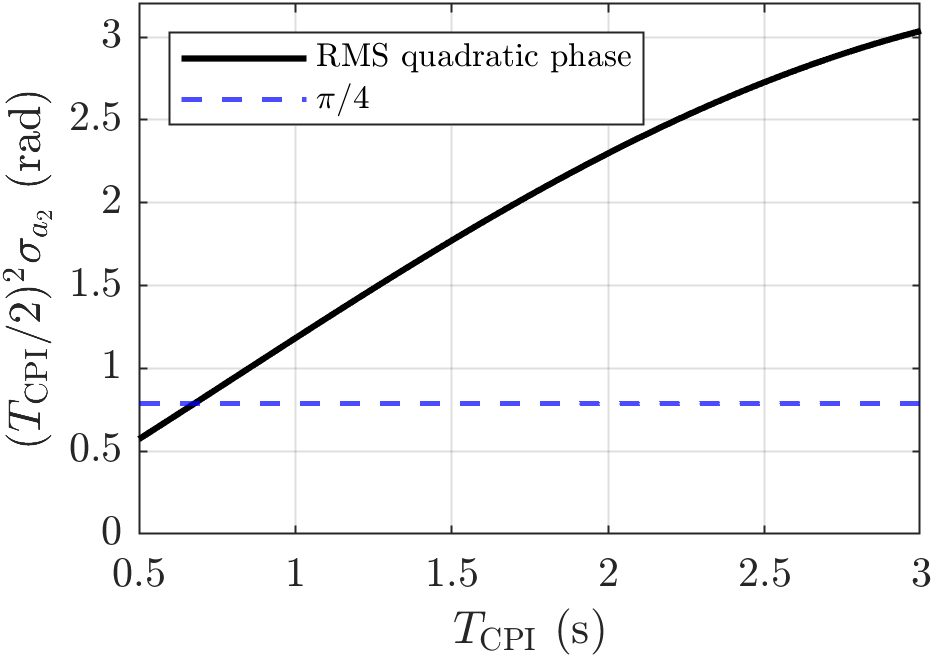}
	\caption{RMS quadratic phase at the CPI edge as a function of $T_{\mathrm{CPI}}$.}
	\label{fig:quadratic_phase_vs_cpi}
\end{figure}

The same PSD gives the CPI-edge RMS quadratic phase in Fig.~\ref{fig:quadratic_phase_vs_cpi}. The commonly used guideline $E_{pn,2}<\pi/4$ \cite{zhang2012robust} gives a duration limit of approximately \SI{0.675}{s} for this quadratic oscillator criterion. This is not a complete direct-imaging limit, since the geometric phase, higher-order oscillator fluctuations and the required aperture must also be assessed. Longer intervals can be considered for autofocus when the required aperture and geometric-model conditions are satisfied.

\subsection{Orbit-Derived Aperture and Geometric Constraints}
\label{subsec:orbit_constraints}
For a candidate interval centered at $t_0$, slow time is measured relative to $t_0$. The target-relative trajectories define the LOS histories in \eqref{bistatic_angle}. In a target-fixed frame, the reference axes are
\begin{equation}
\label{interval_reference_frame}
\begin{aligned}
\mathbf e_y&=\mathbf i_{Bi}(t_0),\\
\mathbf v_\perp&=(\mathbf I-\mathbf e_y\mathbf e_y^{T})\dot{\mathbf i}_{Bi}(t_0),\\
\mathbf e_x&=\mathbf v_\perp/\|\mathbf v_\perp\|,\qquad
\mathbf e_z=\mathbf e_x\times\mathbf e_y.
\end{aligned}
\end{equation}
The axes remain fixed within the interval. Projection of the bisector LOS onto these axes gives $u_j(t)=\mathbf e_j\cdot\mathbf i_{Bi}(t)$, from which
\begin{equation}
\label{interval_viewing_angles}
\theta(t)=\operatorname{atan2}(u_x,u_y),\qquad
\psi(t)=\operatorname{atan2}\!\left(u_z,\sqrt{u_x^2+u_y^2}\right).
\end{equation}
Fitting the angular histories over each candidate interval yields the coefficients in \eqref{rho_coefficients}.

Under the local linear-aperture model, the nominal resolutions are
\begin{equation}
\label{interval_resolution}
\delta_x\simeq\frac{\lambda_{Tx}}{2K_0|\omega_a|T_{\mathrm{CPI}}},\qquad
\delta_y\simeq\frac{c}{2K_0B},
\end{equation}
where $T_{\mathrm{CPI}}$ is the candidate CPI duration and $\lambda_{Tx}=c/f_{Tx}$. The interval must meet the required range and cross-range resolutions. Range-dependent coupling, sampling and aperture weighting are accounted for when applying this criterion.

The quadratic geometric phase is assessed over the target extent $\Omega$ using
\begin{equation}
\label{interval_geometric_excursion}
E_{geom,2}(T_{\mathrm{CPI}})=\frac{4\pi}{\lambda_{Tx}}
\left(\frac{T_{\mathrm{CPI}}}{2}\right)^2
\max_{\mathbf p\in\Omega}|\rho_{2,\mathbf p}|.
\end{equation}
The elevation contribution is included through $\rho_{2,\mathbf p}$. The second-order range approximation is checked against the exact trajectory-derived differential range:
\begin{equation}
\label{interval_range_mismatch}
E_{fit}=\max_{\mathbf p,t_m,\tau}
\frac{2\pi|f_{Tx}+\gamma\tau|}{c}
\left|R^{exact}_{\mathbf p}-R^{(2)}_{\mathbf p}\right|,
\end{equation}
where $R^{exact}_{\mathbf p}=\|\mathbf a_{Tx}-\mathbf p\|+\|\mathbf a_{Rx}-\mathbf p\|-\|\mathbf a_{Tx}\|-\|\mathbf a_{Rx}\|$ and $R^{(2)}_{\mathbf p}$ is given by \eqref{rotation_range_time_polynomial}. For the numerical assessment of residual defocusing, constant and linear slow-time components of the model mismatch are removed before evaluating the residual phase error, as these components affect overall phase and Doppler position rather than focusing. The quadratic geometric phase requires compensation when it exceeds the focusing tolerance. An interval is retained as a candidate only if both the phase error due to the second-order range approximation and the uncompensated elevation-dependent phase remain within the prescribed tolerance.

\subsection{Joint Interval Selection}
Candidate imaging intervals are assessed by varying the center time and aperture duration. The assessment distinguishes the conditions required for the adopted imaging model from the phase errors that can be compensated during autofocus. First, each interval is evaluated against the resolution requirements, the intra-chirp and spatial oscillator phase conditions, and the geometric-model constraints. These conditions define the applicability of the proposed processing framework.

For intervals satisfying these requirements, the quadratic geometric phase and CPI-scale oscillator fluctuations are further assessed to determine the need for autofocus. In particular, phase errors exceeding the tolerance for direct imaging do not necessarily require the interval to be rejected, provided that they can be represented and compensated within the adopted phase model. Such intervals are retained for adaptive autofocus, while those with sufficiently small residual errors may be processed directly. The final interval is selected based on the achieved image quality after processing.

\section{Bistatic Autofocus}
\label{sec:autofocus}
For the candidate intervals retained in Section~\ref{sec:interval_selection}, the common slow-time oscillator model gives
\begin{equation}
	\label{echo_model_common_PN}
	\begin{aligned}
		&	s_{echo}  (\tau,t) \approx \exp\left[j 2 \pi \Delta f_d t_m \right] \exp \left[j  \phi_{pn}(t_m)  \right]   \\
		& \int  \text{rect}\left[	\frac{\tau-\Delta \tau_{\mathbf{p},e}(t)}{T_p}	\right] \sigma(\mathbf{p}) \exp\left[j\phi_{geom,\mathbf{p}}(\tau,t) \right]	 d \mathbf{p}.	
	\end{aligned}
\end{equation}
where the oscillator phase noise is modeled as common across the target, while the quadratic geometric phase varies spatially. The proposed autofocus algorithm includes compensation steps for both the common phase and the spatially variant phase.

The following preprocessing steps are performed before autofocus. The translational component $\phi_{trans}(\tau,t)$ is first removed by translational motion compensation. Then, coarse centering of range and Doppler is performed to partially compensate for the shifts caused by timing and carrier-frequency offsets. The resulting beat signal is denoted by $s_{pre}(\tau,t_m)$, and its remaining geometric phase can be written as
\begin{equation}
	\label{echo_after_tmc_centering}
	\begin{aligned}
		&\phi_{geom,pre,\mathbf{p}}(\tau,t_m)
		=2\pi\Delta f_d^{\mathrm{res}}t_m
		-\frac{4\pi}{\lambda_{Tx}}
		\left(\rho_{1,\mathbf{p}}t_m+\rho_{2,\mathbf{p}}t_m^2\right)\\
		&\qquad
		-4\pi\frac{\gamma\tau}{c}
		\left(\Delta R_{\mathbf{o}}^{\mathrm{res}}
		+\rho_{0,\mathbf{p}}+\rho_{1,\mathbf{p}}t_m+\rho_{2,\mathbf{p}}t_m^2\right)\\
		&\qquad
		+\phi_{trans}^{\mathrm{res}}(t_m)
	\end{aligned}
\end{equation}
where $\phi_{trans}^{\mathrm{res}}(t_m)$ is the residual phase of translational motion compensation, $\Delta R_{\mathbf{o}}^{\mathrm{res}}$ and $\Delta f_d^{\mathrm{res}}$ are the residual range-envelope and Doppler displacements after centering, respectively, and $\lambda_{Tx} = c/f_{Tx}$ is the wavelength corresponding to transmitter carrier frequency. The term $-4\pi\gamma\tau\rho_{1,\mathbf{p}}t_m/c$ represents the first-order range-cell migration, which is corrected by the Keystone transform within the common-phase compensation in Section~\ref{subsec:common_phase}.

To facilitate the compensation of spatially variant phase errors in the range--Doppler domain, the position-dependent quadratic phase coefficient is expressed in terms of range and Doppler frequencies. Let $(\hat{f}_{r,\mathbf{p}},\hat{f}_{d,\mathbf{p}})$ and $(f_{r,\mathbf{p}},f_{d,\mathbf{p}})$ denote the observed and ideal range--Doppler coordinates of a scattering center at $\mathbf{p}$, respectively. The range-frequency relationship is given by
\begin{equation}
	\label{centered_range_position}
	\begin{aligned}
\hat{f}_{r,\mathbf p}
		&=f_{r,\mathbf p}+\Delta f_r^{\mathrm{res}},\\
		f_{r,\mathbf p}
		&=\frac{2\gamma}{c}\rho_{0,\mathbf p}
		=\frac{2\gamma K_0}{c}p_y,
	\end{aligned}
\end{equation}
where $\Delta f_r^{\mathrm{res}}$ is the residual range-frequency displacement after centering. Similarly, the Doppler-frequency relationship is given by
\begin{equation}
	\label{centered_doppler_position}
	\begin{aligned}
\hat{f}_{d,\mathbf p}
		&=f_{d,\mathbf p}+\Delta f_d^{\mathrm{res}},\\
		f_{d,\mathbf p}
		&=-\frac{2}{\lambda_{Tx}}\rho_{1,\mathbf p}=-\frac{2K_0\omega_a}{\lambda_{Tx}}p_x
		-\frac{K_1c}{\gamma K_0\lambda_{Tx}}f_{r,\mathbf p},
	\end{aligned}
\end{equation}
where $\Delta f_d^{\mathrm{res}}$ is the residual Doppler displacement after centering. Accordingly, the coordinates are represented by
\begin{equation}
	\label{coordinates_from_centered_positions}
	\begin{aligned}
		p_y
		&=\frac{c}{2\gamma K_0}
\left(\hat{f}_{r,\mathbf p}-\Delta f_r^{\mathrm{res}}\right),\\
		p_x
		&=-\frac{\lambda_{Tx}}{2K_0\omega_a}
\left(\hat{f}_{d,\mathbf p}-\Delta f_d^{\mathrm{res}}\right) -\frac{K_1c}{2\gamma K_0^2\omega_a}
\left(\hat{f}_{r,\mathbf p}-\Delta f_r^{\mathrm{res}}\right).
	\end{aligned}
\end{equation}
Substituting \eqref{coordinates_from_centered_positions} into $\rho_{2,\mathbf p}$ in \eqref{rho_coefficients} gives
\begin{equation}
	\label{rho_2_centered_coordinate_domain}
	\begin{aligned}
	\rho_{2,\mathbf p}
=&q_r\left(\hat{f}_{r,\mathbf p}-\Delta f_r^{\mathrm{res}}\right)
+q_d\left(\hat{f}_{d,\mathbf p}-\Delta f_d^{\mathrm{res}}\right)\\
	& \qquad +\frac{1}{2}K_0\alpha_e p_z,
		\end{aligned}
\end{equation}
where
\begin{equation}
	\label{rho_2_coordinate_coefficients}
	\begin{aligned}
		q_r
		&=\frac{c}{2\gamma K_0}\left[
		K_2-\frac{1}{2}K_0\omega_a^2
		-\left(K_1\omega_a+\frac{1}{2}K_0\alpha_a\right)
		\frac{K_1}{K_0\omega_a}
		\right],\\
		q_d
		&=-\left(K_1\omega_a+\frac{1}{2}K_0\alpha_a\right)
		\frac{\lambda_{Tx}}{2K_0\omega_a}.
	\end{aligned}
\end{equation}

The common phase term, comprising the residual translational phase and the quadratic phase caused by the residual displacements in the range--Doppler plane, and the spatially variant quadratic phase term are given by
\begin{equation}
	\label{centered_quadratic_phase}
	\begin{aligned}
		&\phi_{geom,com}(t_m) = \phi_{trans}^{\mathrm{res}}(t_m)+\left( C_{2,r}\Delta f_r^{\mathrm{res}}	+C_{2,d}\Delta f_d^{\mathrm{res}} \right) t_m^2 \\
		&\phi_{geom,sv,\mathbf{p}}(t_m) = -\left( C_{2,r}\hat{f}_{r,\mathbf p} + C_{2,d}\hat{f}_{d,\mathbf p} + C_{2,z}p_z \right) t_m^2
	\end{aligned}
\end{equation}
where

\begin{equation}
	\label{centered_quadratic_phase_coefficients}
	\begin{aligned}
		C_{2,r}
		&=\frac{4\pi}{\lambda_{Tx}}q_r,
		C_{2,d} =\frac{4\pi}{\lambda_{Tx}}q_d,\\
		C_{2,z}
		&=\frac{2\pi K_0\alpha_e}{\lambda_{Tx}}.
	\end{aligned}
\end{equation}

\subsection{Common-Phase Compensation}
\label{subsec:common_phase}

The common phase is a combination of the common geometric phase and the range-independent phase noise
\begin{equation}
	\label{common_phase_decomposition}
	\phi_{com}(t_m) = \phi_{geom,com}(t_m) + \phi_{pn}(t_m)
\end{equation}
Since the common phase is identical for all scattering centers, a variety of mature autofocus algorithms can be applied. In this work, minimum-entropy autofocus (MEA) is adopted because it estimates the entire $\phi_{com}(t_m)$ nonparametrically, accounting for both $\phi_{pn}(t_m)$ and the possibly non-smooth $\phi_{trans}^{\mathrm{res}}(t_m)$. The first-order range-cell migration is corrected together with the common phase error, and the common phase is estimated by minimizing the entropy of the range--Doppler image,
\begin{equation}
	\label{common_phase_entropy_estimation}
	\begin{aligned}
		\widehat{\phi}_{com}(t_m)
		&=\underset{\phi(t_m)}{\operatorname{arg\,min}}\;
		\mathrm{IE}(I_{\phi}),\\
		&I_{\phi}
		=\mathcal{F}_{t_m}\left\{
		\mathcal{F}_{\tau}\Bigl\{\mathcal{K}\bigl\{s_{pre}(\tau,t_m)
		\exp\!\left[-j\phi(t_m)\right]\bigr\}\Bigr\}\right\},
	\end{aligned}
\end{equation}
where $\mathcal{K}\{\cdot\}$ denotes the Keystone transform, $\mathcal{F}_{\tau}\{\cdot\}$ denotes the range Fourier transform, and $\mathcal{F}_{t_m}\{\cdot\}$ denotes the azimuth Fourier transform. Since the Keystone transform $\mathcal{K}$ is linear in the data, the entropy gradient with respect to $\phi(t_m)$ can be obtained through its adjoint $\mathcal{K}^{H}$, and the minimization is solved by the Broyden--Fletcher--Goldfarb--Shanno (BFGS) algorithm \cite{Fletcher1970}. The constant and linear components of $\phi(t_m)$ are removed because they only introduce an absolute phase and a Doppler shift, respectively. The entropy is defined as
\begin{equation}
	\label{image_entropy_definition}
	\begin{aligned}
		\mathrm{IE}(I)&=-\sum_{n,k}P[n,k]\ln P[n,k],\\
		P[n,k]&=\frac{|I[n,k]|^2}{\sum_{n,k}|I[n,k]|^2},
	\end{aligned}
\end{equation}
where $n$ and $k$ are the range and Doppler indices on the discrete range--Doppler grid. The range profile after common-phase correction is denoted by $s_{com}(\hat{f}_r,t_m)=\mathcal{F}_{\tau}\{\mathcal{K}\{s_{pre}(\tau,t_m)\exp[-j\hat{\phi}_{com}(t_m)]\}\}$.

\subsection{Spatially Variant and Residual Common Quadratic Phase Compensation}

After compensating $\widehat{\phi}_{\mathrm{com}}(t_m)$, the remaining quadratic phase is modeled as
\begin{equation}
	\label{residual_quadratic_phase_model}
\phi_{2,\mathrm{res}}(\hat{f}_r,\hat{f}_d,t_m)
	=\left(
	C_{2,0}^{\mathrm{res}}
-C_{2,r}\hat{f}_r
-C_{2,d}\hat{f}_d
	\right)t_m^{2},
\end{equation}
where $C_{2,0}^{\mathrm{res}}$ is the residual common quadratic phase coefficient remaining after common-phase compensation.

For compact notation, the coefficients and range--Doppler basis are defined as
\begin{equation}
	\label{spatial_quadratic_vector}
	\begin{aligned}
		\mathbf c
		&=\begin{bmatrix}
			C_{2,0}^{\mathrm{res}}&C_{2,r}&C_{2,d}
		\end{bmatrix}^{T},\\
\mathbf b(\hat{f}_r,\hat{f}_d)
		&=\begin{bmatrix}
			1&-\hat{f}_r&-\hat{f}_d
		\end{bmatrix}^{T}.
	\end{aligned}
\end{equation}
With one coefficient vector $\mathbf c$, the range--Doppler image is formed through pixel-wise matched filtering as
\begin{equation}
	\label{spatial_quadratic_trial_image}
	\begin{aligned}
	I_{\mathbf c}(\hat{f}_r,\hat{f}_d)
	={}&\sum_m s_{com}(\hat{f}_r,t_m)\\
	&\times\exp\!\left(-j2\pi\hat{f}_dt_m\right)\\
	&\times\exp\!\left[-j\mathbf b^{T}(\hat{f}_r,\hat{f}_d)
	\mathbf c\,t_m^2\right],
	\end{aligned}
\end{equation}
The residual quadratic phase coefficients are also estimated by minimizing image entropy:
\begin{equation}
	\label{spatial_quadratic_entropy_estimation}
	\widehat{\mathbf c}
	=\begin{bmatrix}
		\widehat{C}_{2,0}^{\mathrm{res}}&
		\widehat{C}_{2,r}&
		\widehat{C}_{2,d}
	\end{bmatrix}^{T}
	=\underset{\mathbf c}{\operatorname{arg\,min}}\;
	\mathrm{IE}\!\left(I_{\mathbf c}\right).
\end{equation}

The minimization in \eqref{spatial_quadratic_entropy_estimation} is also solved using the BFGS algorithm. To improve computational efficiency, the analytical gradient of the image entropy with respect to the coefficient vector is derived. For the $l$-th element of $\mathbf c$, differentiating \eqref{spatial_quadratic_trial_image} gives
\begin{equation}
	\label{spatial_quadratic_image_derivative}
	\begin{aligned}
	\frac{\partial I_{\mathbf c}(\hat{f}_r,\hat{f}_d)}
	{\partial c_l}
	={}&\sum_m \left[ -jb_l(\hat{f}_r,\hat{f}_d)t_m^2 \right] 
	s_{com}(\hat{f}_r,t_m)\\
	&\times\exp\!\left(-j2\pi\hat{f}_dt_m\right)
	\exp\!\left[-j\mathbf b^{T}(\hat{f}_r,\hat{f}_d)
	\mathbf c\,t_m^2\right].
	\end{aligned}
\end{equation}
Let $G[n,k]=|I_{\mathbf c}[n,k]|^2$, $E=\sum_{n,k}G[n,k]$, and $P[n,k]=G[n,k]/E$. The derivative of the image intensity is
\begin{equation}
	\label{derivative_image_intensity}
	\frac{\partial G[n,k]  }{\partial c_l} = 2 \mathrm{Re} \left\{ I_{\mathbf{c}}^*[n,k]  \frac{\partial I_{\mathbf{c}}[n,k]}{\partial c_l}    \right\}.
\end{equation}
The entropy gradient can then be expressed as
\begin{equation}
\label{entropy_gradient}
\frac{\partial \mathrm{IE}  }{\partial c_l} = -\frac{1}{\sum_{n,k}|I[n,k]|^2} \sum_{n,k}\left(\ln P[n,k]+\mathrm{IE} \right) \frac{\partial G[n,k]}{\partial c_l}.
\end{equation}
The entropy gradient with respect to the coefficient vector can be expressed as
\begin{equation}
	\label{entropy_gradient_vector}
	\nabla \mathrm{IE} \left(\mathbf{c}\right) = \left[\frac{\partial \mathrm{IE}  }{\partial c_1}, \frac{\partial \mathrm{IE}  }{\partial c_2}, \frac{\partial \mathrm{IE}  }{\partial c_3}      \right]^T.
\end{equation}

The analytical gradient in \eqref{entropy_gradient_vector} is incorporated into the BFGS algorithm. Let $\mathbf g_i=\nabla\mathrm{IE}(\mathbf c_i)$. At the $i$-th iteration, the descent direction and coefficients are updated by
\begin{equation}
	\label{spatial_quadratic_bfgs_1}
	\begin{aligned}
		\mathbf v_i&=-\mathbf H_i\mathbf g_i,\\
		\mathbf c_{i+1}&=\mathbf c_i+\alpha_i\mathbf v_i,\\
		\Delta\mathbf c_i&=\mathbf c_{i+1}-\mathbf c_i,\\
		\Delta\mathbf g_i&=\mathbf g_{i+1}-\mathbf g_i,\\
		\mu_i&=\left(\Delta\mathbf g_i^{T}\Delta\mathbf c_i\right)^{-1},\\
		\mathbf H_{i+1}
		&=\left(\mathbf I-\mu_i\Delta\mathbf c_i\Delta\mathbf g_i^{T}\right)
		\mathbf H_i
		\left(\mathbf I-\mu_i\Delta\mathbf g_i\Delta\mathbf c_i^{T}\right)\\
		&\quad+\mu_i\Delta\mathbf c_i\Delta\mathbf c_i^{T}.
	\end{aligned}
\end{equation}
where $\alpha_i$ is the line-search step size, $\mathbf v_i$ is the descent direction, and $\mathbf H_i\approx[\nabla^2\mathrm{IE}(\mathbf c_i)]^{-1}$ is the inverse-Hessian approximation. The iteration terminates when the entropy gradient or coefficient increment is sufficiently small.  Finally, \eqref{spatial_quadratic_trial_image} is evaluated using $\widehat{\mathbf c}$ to form the focused range--Doppler image.

\section{Experiments}
\label{sec:experiments}

This section presents numerical simulations and laboratory experiments to evaluate the proposed imaging interval selection and autofocus framework.

\begin{figure*}[!t]
	\centering
	\subfloat[]{
		\centering
		\includegraphics[height=0.255\textwidth]{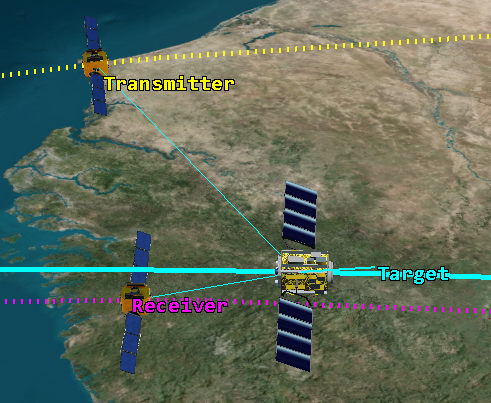}
	}
	\hspace{0.01\textwidth}
	\subfloat[]{
		\centering
		\includegraphics[height=0.255\textwidth]{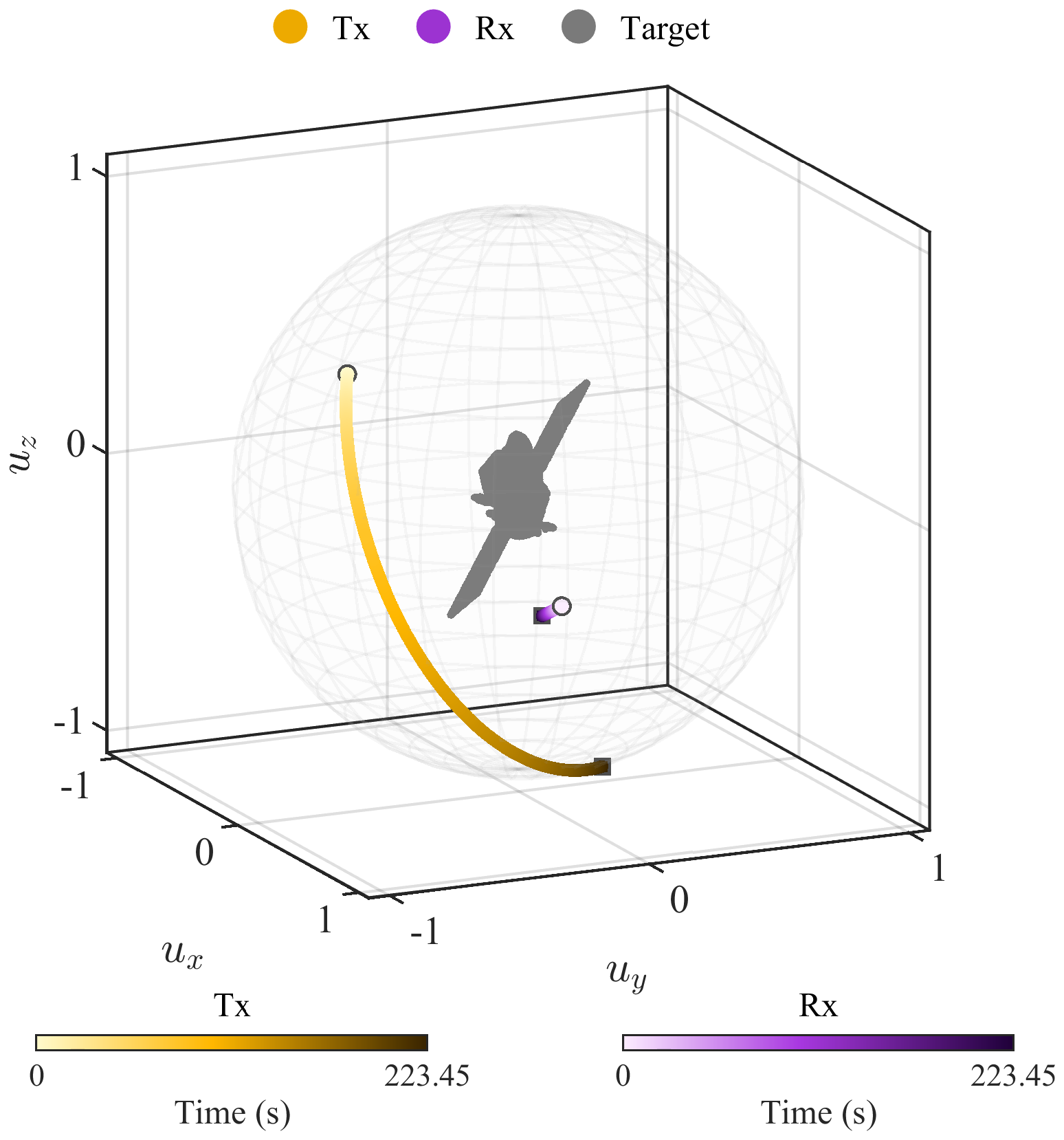}
	}
	\hspace{0.01\textwidth}
	\subfloat[]{
		\centering
		\includegraphics[height=0.255\textwidth]{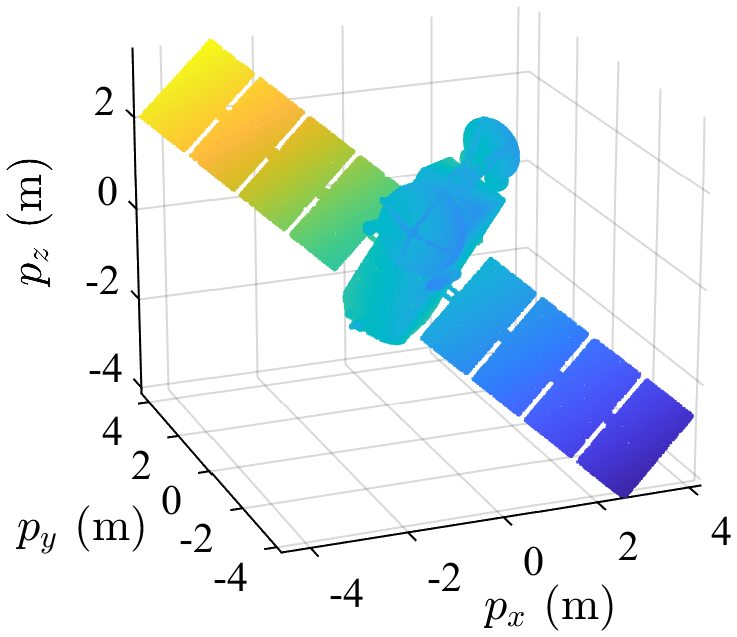}
	}
	\caption{Spaceborne bistatic simulation setup. (a) Orbital configuration. (b) Target-centered Tx and Rx directions over the full interval. The directions are normalized to unit length, with $u_x$, $u_y$, and $u_z$ denoting their components in a local Cartesian frame, and the target model is scaled for display.  (c) Target model.}
	\label{fig:simulation_setup}
\end{figure*}

The spaceborne orbital scenario of bistatic ISAR used in the simulation is shown in Fig.~\ref{fig:simulation_setup}. The target is a defunct satellite to be monitored, and the Rx is an inspection satellite coplanar with it, at altitudes of \SI{500}{km} and \SI{470}{km}, respectively, with an inclination of $28.5^\circ$. The Tx is at \SI{450}{km} in a different orbital plane with an inclination of $38.5^\circ$. The Tx and target orbital planes intersect, and the bistatic encounter occurs when both satellites pass near this intersection with the Tx and Rx within the nominal sensing range of the target~\cite{ref_sbisar}. Such close-approach geometries are common in LEO and particularly frequent at mid-to-high latitudes~\cite{bhatia2023conjunction}. During the encounter, the Rx--target geometry remains quasi-static, and the angular aperture is mainly provided by the Tx pass, as illustrated in Fig.~\ref{fig:simulation_setup}(a) and Fig.~\ref{fig:simulation_setup}(b).


The distributed point-scattering target model is shown in Fig.~\ref{fig:simulation_setup}(c). In simulation, only scattering centers contributing to the bistatic returns, approximated by those illuminated by the Tx and visible to the Rx, are retained. Independent Tx and Rx oscillator phase-noise realizations are generated according to the PSD in Section~\ref{subsec:pll_spectrum} and applied with the propagation delays of individual scattering centers. The experiments first examine interval selection over the available bistatic encounter and then compare imaging and autofocus performance at a fixed center time. The remaining simulation parameters are summarized in Table \ref{tab:simulation_parameters}.

\begin{table}[htbp]
	\centering
	\caption{Key Simulation Parameters.}
	\label{tab:simulation_parameters}
	\renewcommand\arraystretch{1.15}
	\footnotesize
	\begin{tabular}{@{}lll@{}}
		\hline
		\hline
		Parameter & Symbol & Value \\
		\hline
		Carrier frequency & $f_c$ & \SI{300}{GHz} \\
		Bandwidth & $B$ & \SI{20}{GHz} \\
		Chirp duration & $T_p$ & \SI{20.48}{\micro s} \\
		Sampling frequency & $F_s$ & \SI{100}{MHz} \\
		Pulse repetition frequency & PRF & \SI{200}{Hz} \\
		Coherent processing interval & $T_{\mathrm{CPI}}$ & 0.5 to 5 s \\
		Time offset & $\Delta\tau_s$ & \SI{10}{ns} \\
		Carrier-frequency offset & $\Delta f$ & \SI{1}{Hz} \\
		\hline
	\end{tabular}
\end{table}

\subsection{Orbit-Based Imaging Interval Selection}
\label{subsec:experiment_interval_selection}
The required nominal range and cross-range resolutions are \SI{0.01}{m} and \SI{0.05}{m}, respectively. The bistatic encounter, defined by a sum of the Tx--target and Rx--target ranges below \SI{200}{km}, spans \SI{223.45}{s}. On the evaluation grid, candidate center times are sampled every \SI{2}{s}, and $T_{\mathrm{CPI}}$ ranges from $0.5$ to \SI{5}{s} in steps of \SI{0.25}{s}. Only windows contained within the encounter are evaluated. A target extent of $\pm\SI{5}{m}$ along each local imaging axis is used.

\begin{figure}[htbp]
	\centering
	\subfloat[Cross-range resolution.\label{fig:orbit_cross_range_resolution}]{%
		\includegraphics[width=0.24\textwidth]{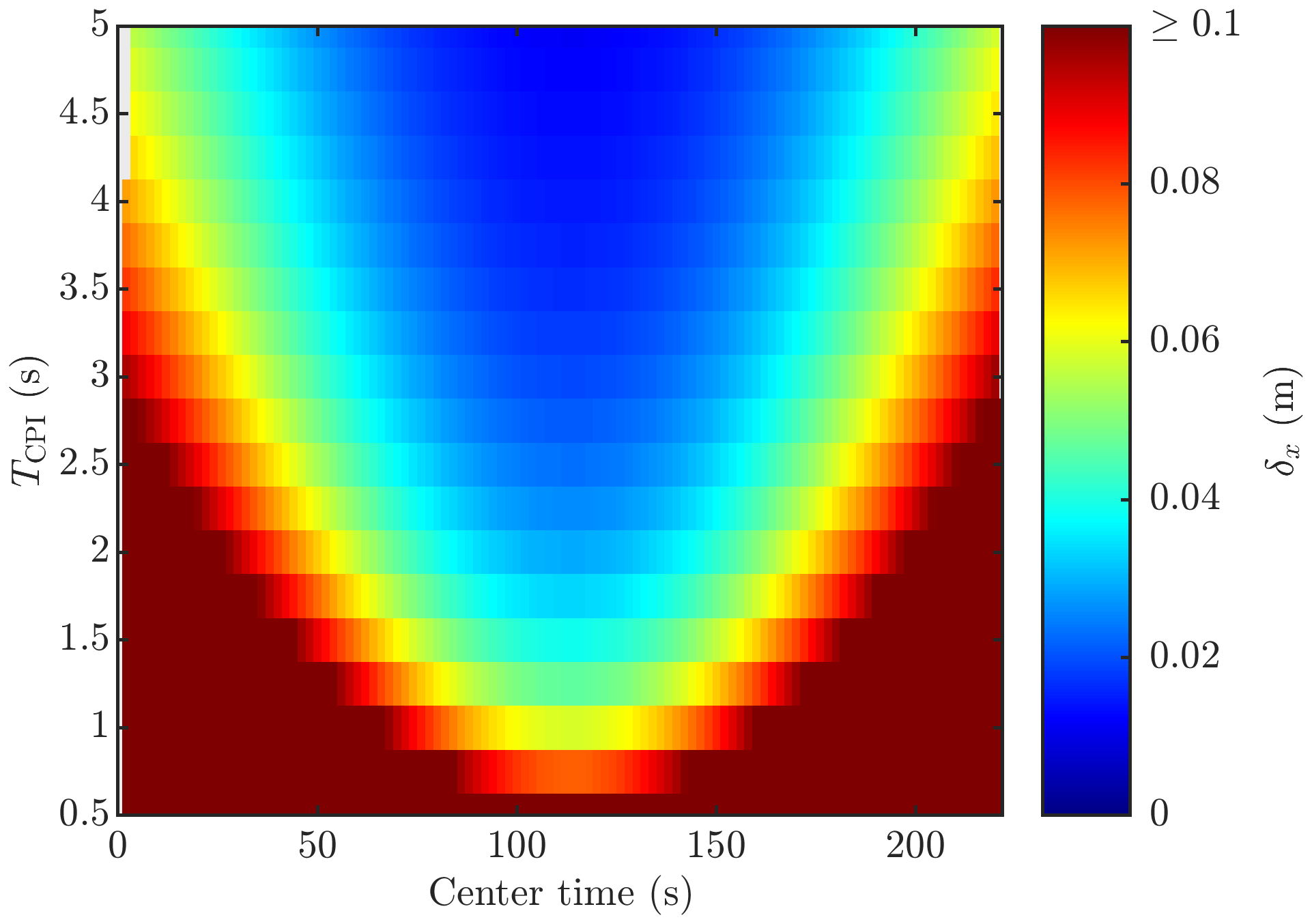}}\hfill
	\subfloat[Geometric phase approximation error.\label{fig:orbit_model_error}]{%
		\includegraphics[width=0.24\textwidth]{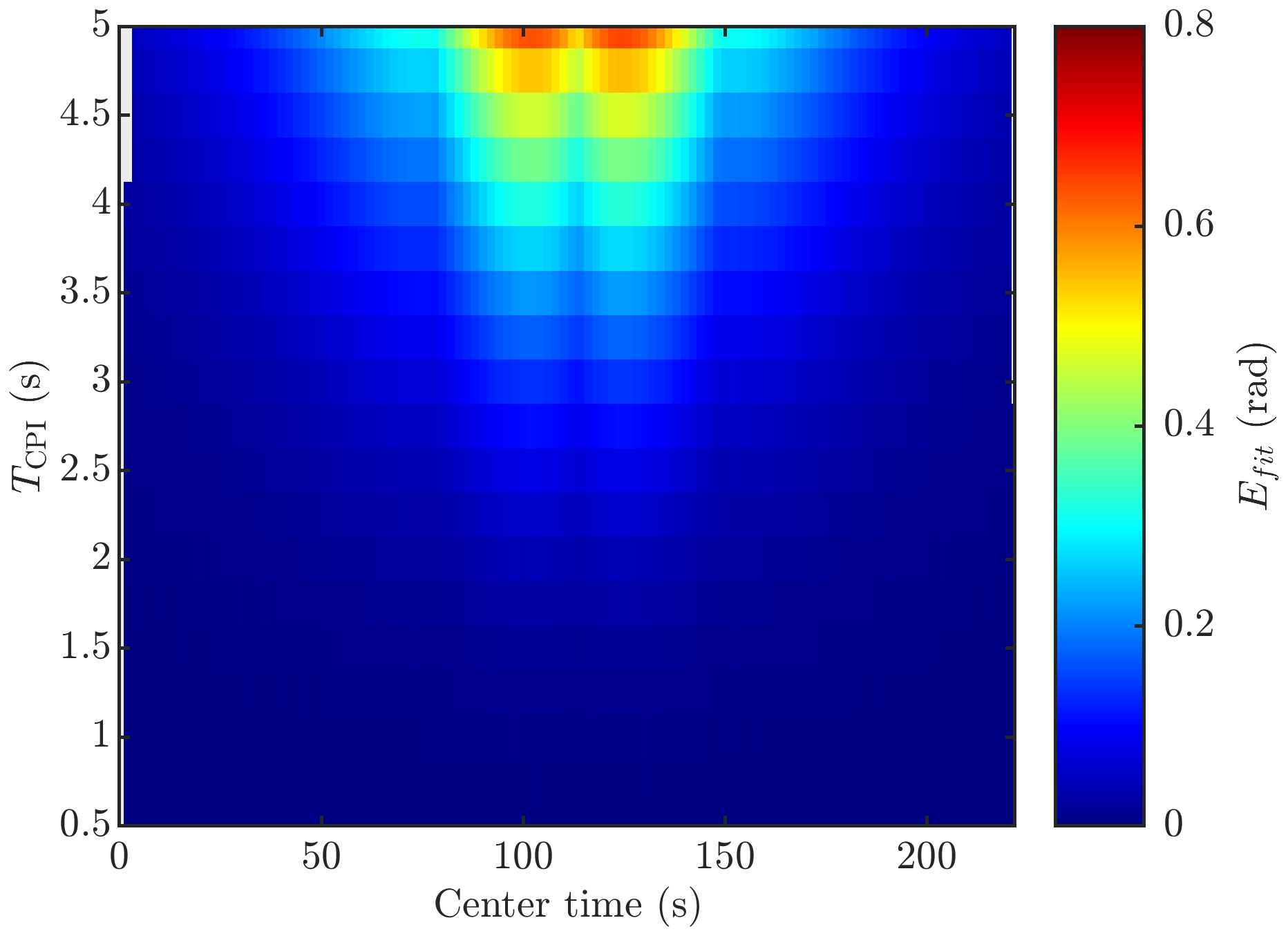}}\\[1ex]
	\subfloat[Quadratic geometric phase.\label{fig:orbit_quadratic_phase}]{%
		\includegraphics[width=0.24\textwidth]{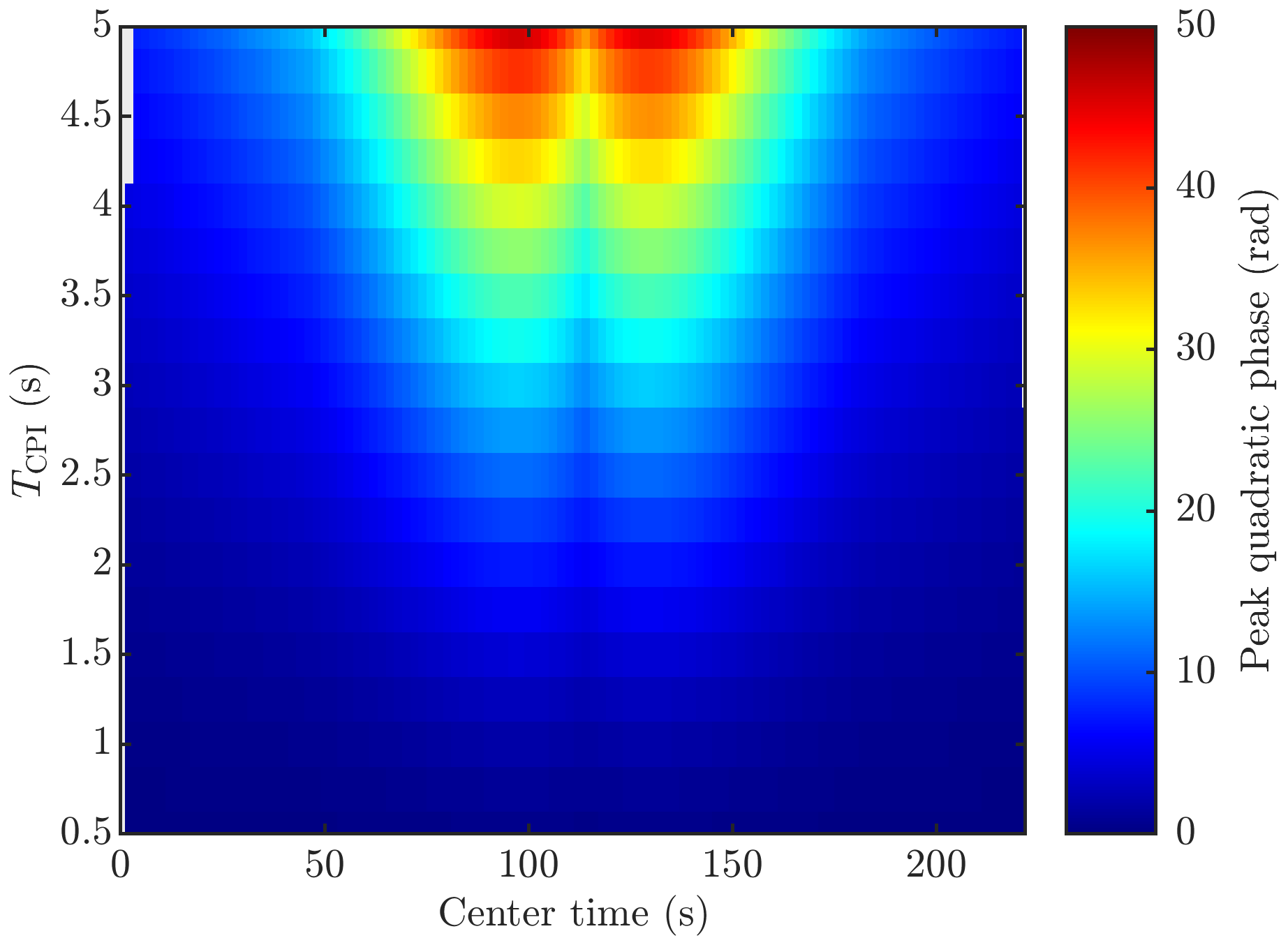}}\hfill
	\subfloat[Elevation quadratic phase.\label{fig:orbit_elevation_phase}]{%
		\includegraphics[width=0.24\textwidth]{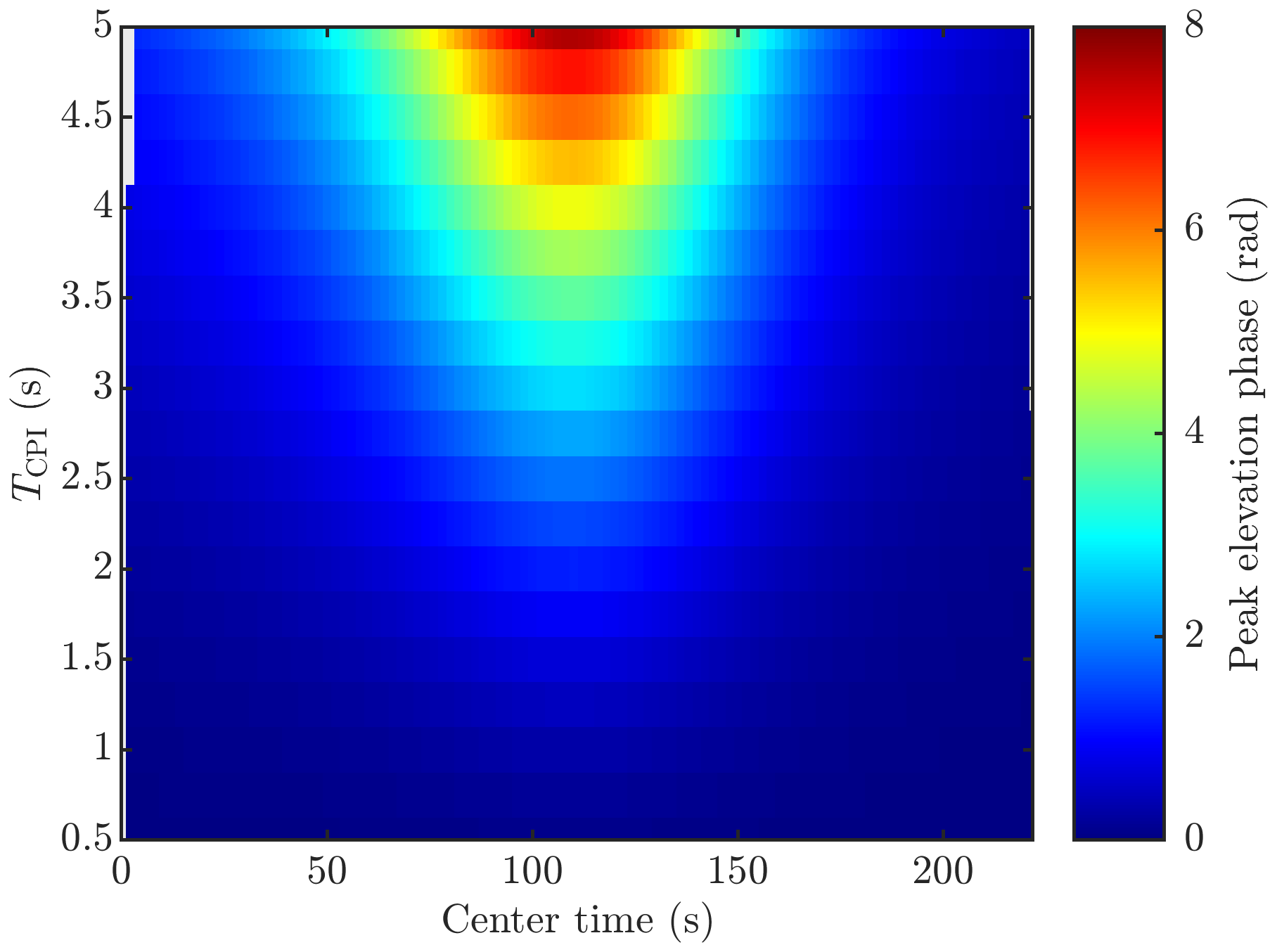}}
	\caption{Orbit-based interval assessment versus center time and CPI duration for a target extent of $\pm\SI{5}{m}$ along each local axis. (a) Nominal cross-range resolution (below \SI{0.1}{m}). (b) Maximum phase approximation error of the second-order geometric model after removing constant and linear slow-time components. (c) Maximum quadratic geometric phase magnitude at the CPI edge, including contributions from all three spatial coordinates. (d) Maximum uncompensated elevation-dependent quadratic phase magnitude at the CPI edge for $|p_z|\leq\SI{5}{m}$.}
	\label{fig:orbit_interval_assessment}
\end{figure}

Fig.~\ref{fig:orbit_interval_assessment} presents the assessment of candidate imaging intervals, based on the estimates derived in Sections~\ref{sec:signal_model} and~\ref{sec:interval_selection}, in terms of resolution, geometric-model accuracy, and phase compensation requirements. Fig.~\ref{fig:orbit_cross_range_resolution} shows the achievable cross-range resolution, which generally improves with increasing CPI duration. However, extending the CPI also increases the geometric phase variations and may reduce the accuracy of the adopted phase model. To assess its validity, the second-order approximation is compared with the exact bistatic range history over the target extent. After removing the constant and linear slow-time components, the maximum residual phase error is evaluated, as shown in Fig.~\ref{fig:orbit_model_error}. Fig.~\ref{fig:orbit_quadratic_phase} further shows the maximum quadratic geometric phase at the CPI edge, including contributions from all three spatial coordinates. Unlike the approximation error, a large quadratic phase does not necessarily invalidate the imaging interval, but indicates the need for phase compensation. Finally, Fig.~\ref{fig:orbit_elevation_phase} shows the elevation-dependent quadratic phase for $|p_z|\leq\SI{5}{m}$, which is not explicitly modeled by the proposed two-dimensional autofocus method.

\begin{figure}[htbp]
\centering
\includegraphics[width=0.7\columnwidth]{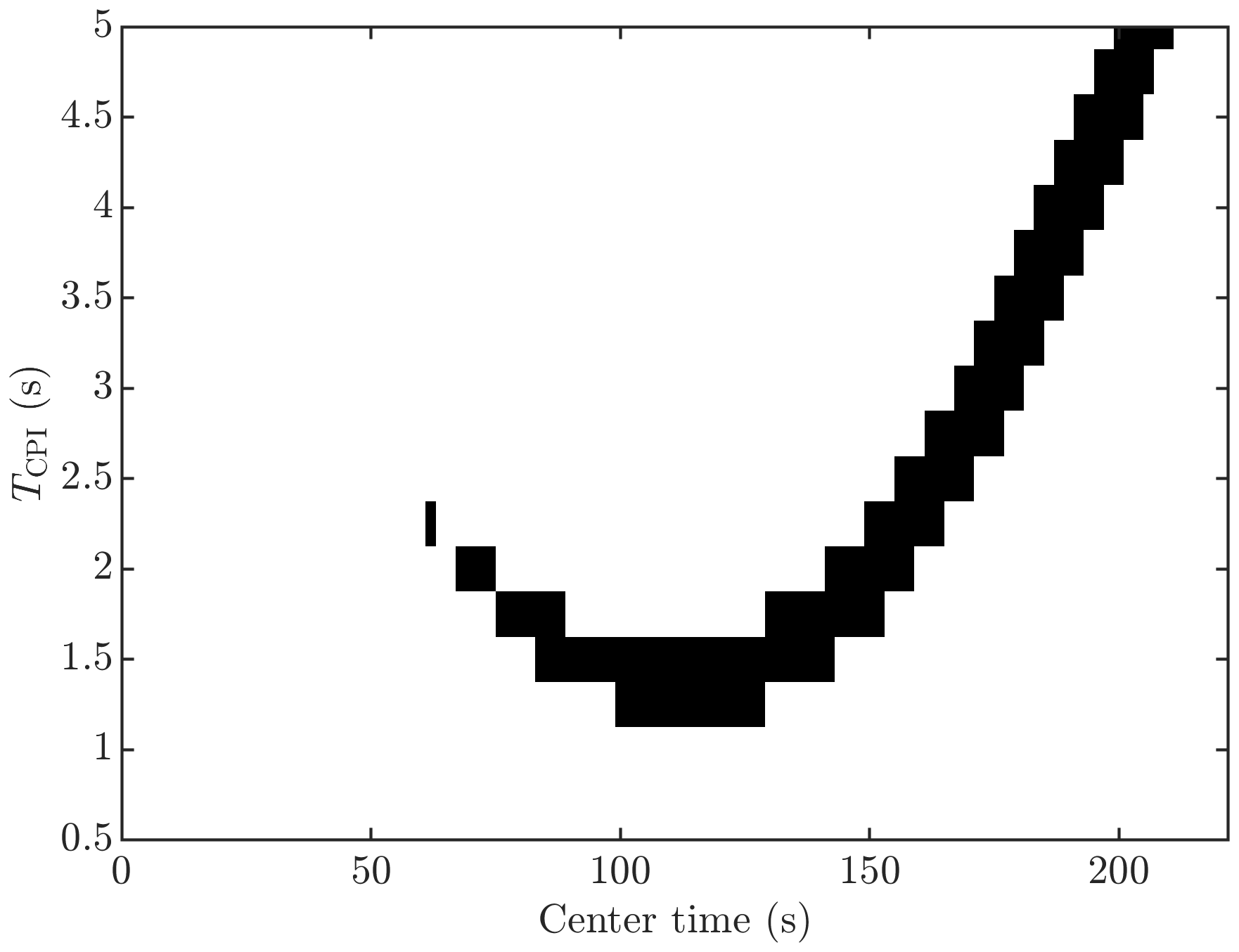}
\caption{Candidate intervals (black), meeting the resolution requirement with small geometric approximation error and elevation-dependent quadratic phase.}
\label{fig:orbit_candidates}
\end{figure}

Fig.~\ref{fig:orbit_candidates} combines these maps, marking the windows that meet the resolution requirement with small geometric approximation error and elevation-dependent quadratic phase (below $\pi/4$). Since the elevation-dependent phase is evaluated over the full target extent without exploiting any target structure, the marked region is conservative. All marked windows still exhibit quadratic geometric phases above \SI{2.25}{rad} and CPIs longer than the \SI{0.675}{s} oscillator limit, and thus require autofocus.

The oscillator phase conditions are assessed separately using the adopted oscillator PSD and radar parameters in Section~\ref{subsec:oscillator_assessment}. The intra-chirp and target-delay analyses confirm that the common slow-time phase model is applicable to the considered radar configuration.

\subsection{Imaging and Autofocus Performance}
\label{subsec:experiment_autofocus}
The center time of \SI{90}{s} is taken to evaluate the proposed autofocus method under different CPI durations. For this interval, the Tx--target and Rx--target slant ranges are approximately \SI{83.7}{km} and \SI{31.7}{km}, respectively, and the bistatic angle is approximately $36.99^\circ$. The interval provides nominal range and cross-range resolutions of \SI{0.0079}{m} and \SI{0.014}{m} for a \SI{5}{s} CPI.

\begin{figure*}[!t]
	\centering
	\includegraphics[width=0.8\textwidth]{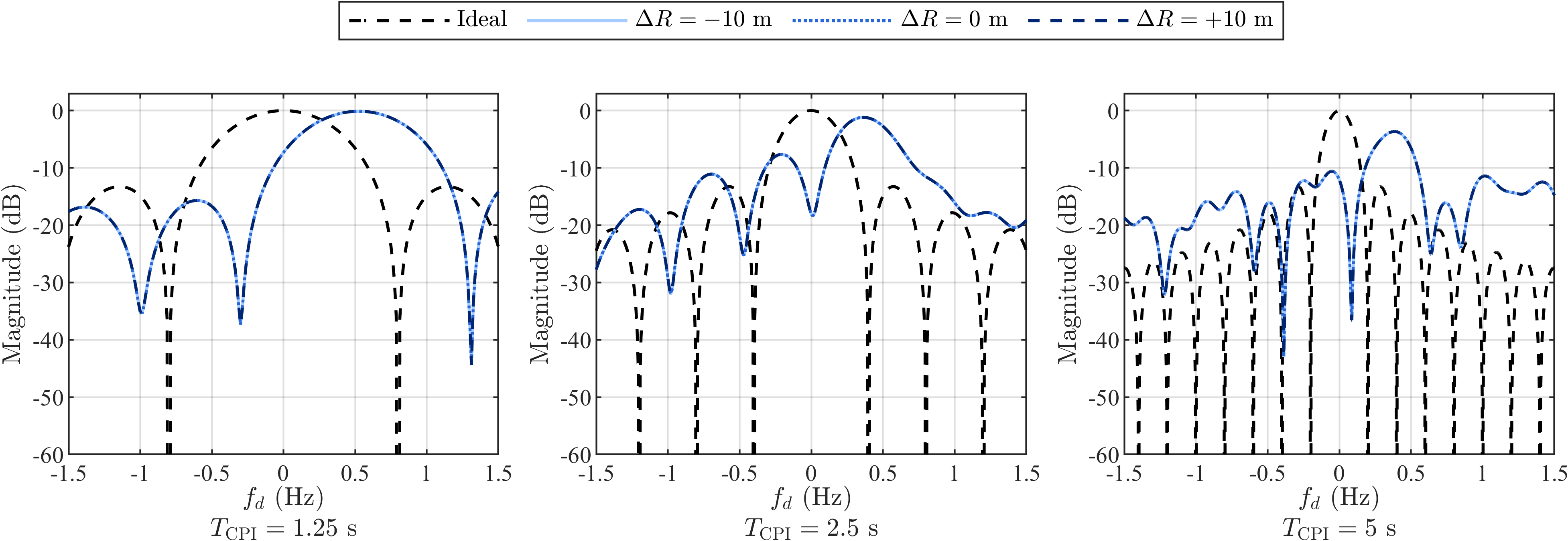}
	\caption{Doppler PSFs at different range offsets and CPI lengths before phase compensation.}
	\label{fig:phase_noise_doppler_range_offsets}
	\vspace{0.5em}
	\includegraphics[width=0.92\textwidth]{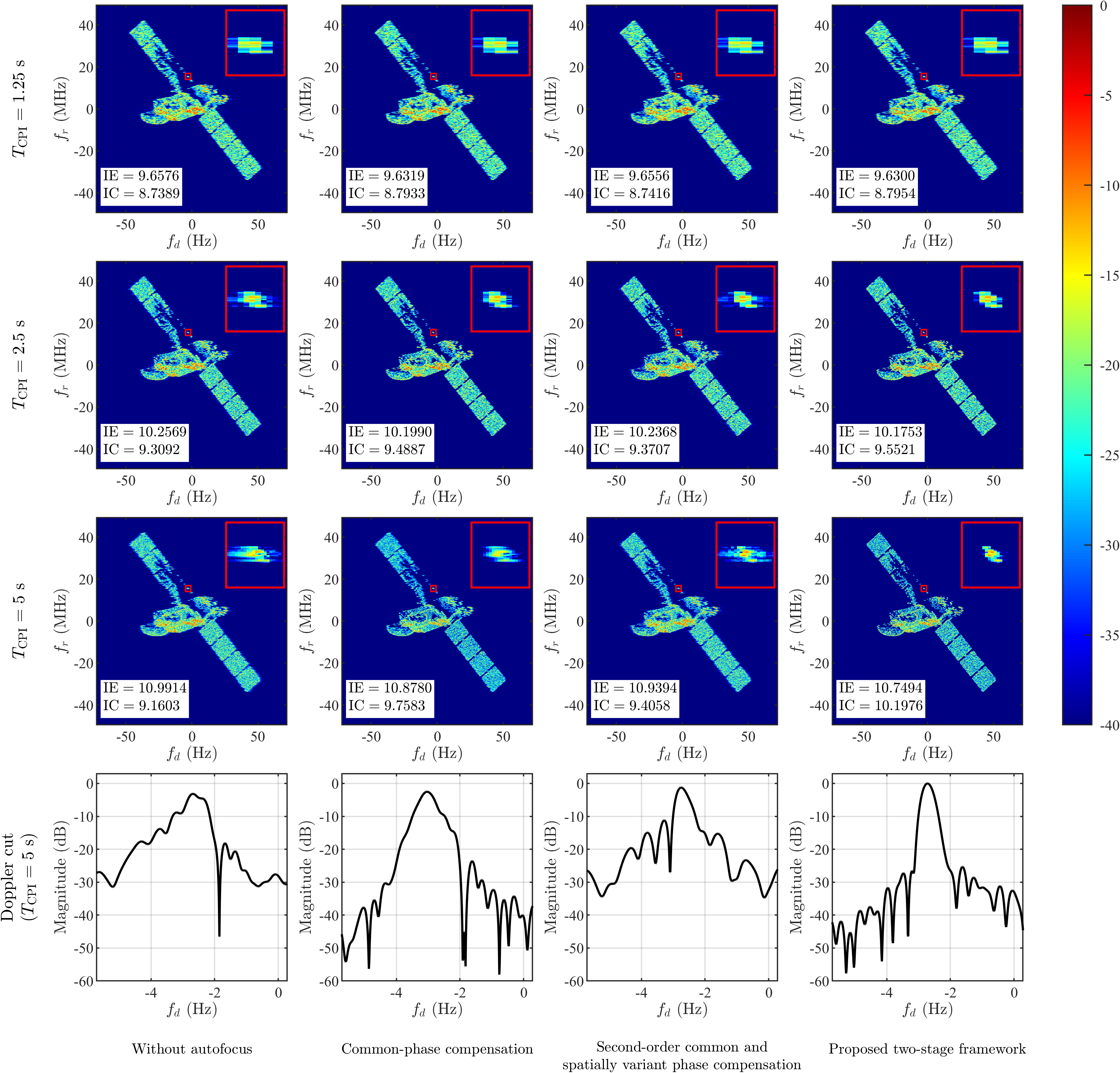}
	\caption{Range--Doppler imaging results for different CPI lengths at an SNR of \SI{20}{dB}, with full-image IE and IC marked. From left to right, the columns correspond to no autofocus, common-phase compensation, joint common and spatially variant phase compensation restricted to the second-order model, and the proposed two-stage framework, respectively. From top to bottom, the first three rows correspond to $T_{\mathrm{CPI}}=1.25$, $2.5$, and \SI{5}{s}, respectively. The insets enlarge the regions marked by the red boxes. The bottom row shows the Doppler cuts through the enlarged scattering center for $T_{\mathrm{CPI}}=\SI{5}{s}$, with \SI{0}{dB} corresponding to the highest peak among the four methods.}
	\label{fig:autofocus_four_case_comparison}
\end{figure*}

For the simulated oscillator phase noise, the intra-chirp phase variation has an RMS of approximately \SI{0.0339}{rad} and introduces only about \SI{0.005}{dB} peak loss in range, and can therefore be neglected. The Doppler point spread functions (PSFs) for different CPI lengths, evaluated at $\Delta R=-10$, $0$, and \SI{10}{m}, are shown in Fig.~\ref{fig:phase_noise_doppler_range_offsets}. For each CPI, the responses at the three range offsets are nearly identical, supporting the range-independent approximation within the considered target extent. The increasing peak loss and sidelobe level also show the accumulated effect of oscillator phase noise as the CPI is extended. After removing the fitted constant, linear, and quadratic components in \eqref{phase_noise_polynomial_decomposition}, the remaining $\epsilon_{pn}(t_m)$ still causes a peak loss of approximately \SI{3.3}{dB} for the \SI{5}{s} CPI. The higher-order fluctuation therefore becomes significant for long CPIs and is compensated by the common-phase compensation in Section~\ref{subsec:common_phase}.

Then, ISAR images obtained by four processing methods are compared: the first forms an image from the preprocessed data after the Keystone transform without autofocus; the second applies common-phase compensation as described in Section~\ref{subsec:common_phase}; the third jointly approximates the common and spatially variant phase errors using the quadratic model in \eqref{residual_quadratic_phase_model} and estimates its coefficients directly from the preprocessed data after the Keystone transform; and the fourth uses the proposed two-stage autofocus framework, in which the common phase is first estimated and compensated using nonparametric MEA, followed by the joint estimation and compensation of the residual common and spatially variant quadratic phase.

Image quality is evaluated using image entropy (IE), defined in \eqref{image_entropy_definition}, and image contrast (IC). The IC is defined as
\begin{equation}
	\label{eq:image_quality_ic}
\mathrm{IC}=\sqrt{NK \sum_{n,k}P[n,k]^2-1}.
\end{equation}
where $P[n,k]$ follows the same definition in \eqref{image_entropy_definition}. Lower IE and higher IC indicate greater energy concentration and better focusing.

The autofocus results for different CPI lengths at a signal-to-noise ratio (SNR) of \SI{20}{dB} are shown in Fig.~\ref{fig:autofocus_four_case_comparison}. Without autofocus, both the common and spatially variant phase errors cause visible cross-range defocusing and lead to the highest entropy. Common-phase compensation reduces the entropy, but defocusing caused by the spatially variant quadratic phase remains. The quadratic-only method cannot fully represent the oscillator phase fluctuations and therefore retains residual defocusing. The proposed framework gives the lowest IE and highest IC for all three CPI lengths, and its improvement becomes more evident as the CPI is extended. The Doppler cuts in the bottom row of Fig.~\ref{fig:autofocus_four_case_comparison} further show that the proposed framework achieves the highest peak and the narrowest mainlobe for the \SI{5}{s} CPI. Although the elevation-dependent quadratic phase in Fig.~\ref{fig:orbit_elevation_phase} exceeds $\pi/4$ for the \SI{2.5}{s} and \SI{5}{s} CPIs, the proposed framework still achieves good focusing. This is because, when the elevation coordinates of the scattering centers can be well approximated as a linear function of their range and cross-range coordinates, e.g., for planar structures such as solar panels, part of the elevation-dependent phase is absorbed by the range- and Doppler-dependent quadratic coefficients. Consequently, for the simulated target, the estimated coefficients deviate from their theoretical values. The magnitude of $\widehat{C}_{2,d}$ is smaller by about 17\% and 18\% for the \SI{2.5}{s} and \SI{5}{s} CPIs, whereas $\widehat{C}_{2,r}$ differs by less than 2\%. Methods that derive rotational parameters or cross-range scaling from these coefficients, e.g.,~\cite{ding2025integration}, may therefore be biased in a target-dependent manner.

\begin{figure*}[!t]
	\centering
	\includegraphics[width=0.9\textwidth]{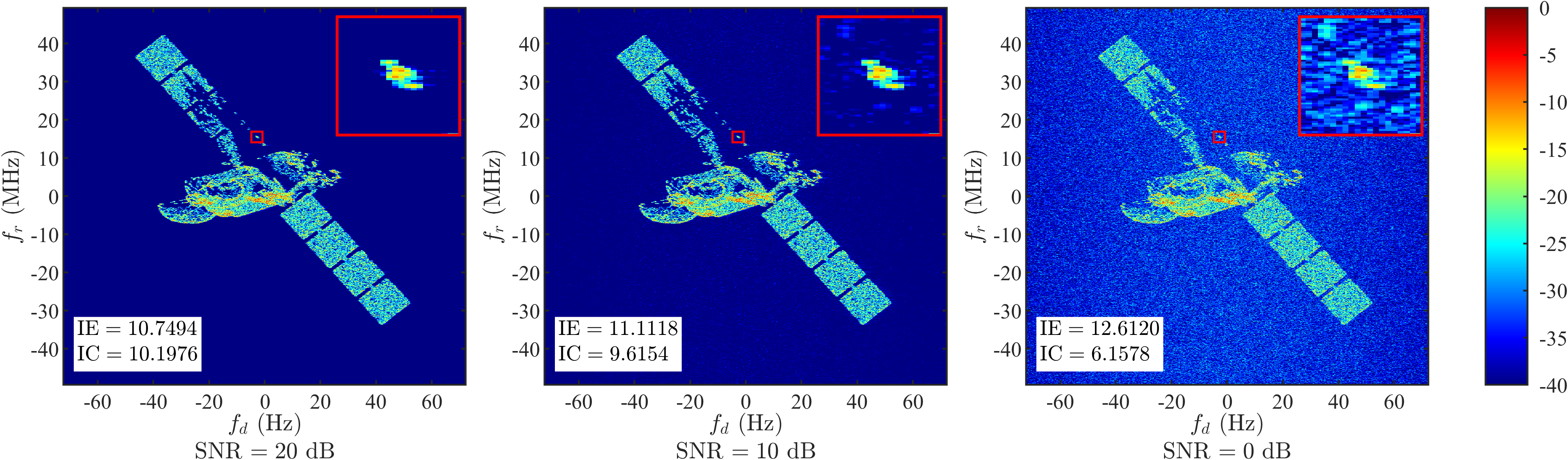}
	\caption{Range--Doppler imaging results of the proposed two-stage framework for a \SI{5}{s} CPI at different SNRs, with full-image IE and IC marked. Each displayed panel is normalized to its peak magnitude. The insets enlarge the regions marked by the red boxes.}
	\label{fig:autofocus_snr_robustness}
\end{figure*}

The robustness of the proposed framework is further evaluated using the \SI{5}{s} CPI at SNRs of $20$, $10$, and \SI{0}{dB}. As shown in Fig.~\ref{fig:autofocus_snr_robustness}, although the noise floor increases as the SNR decreases, the target structure remains visibly focused at an SNR of \SI{0}{dB} in this simulated scenario.

\begin{figure}[htbp]
	\centering
	\includegraphics[width=0.7\columnwidth]{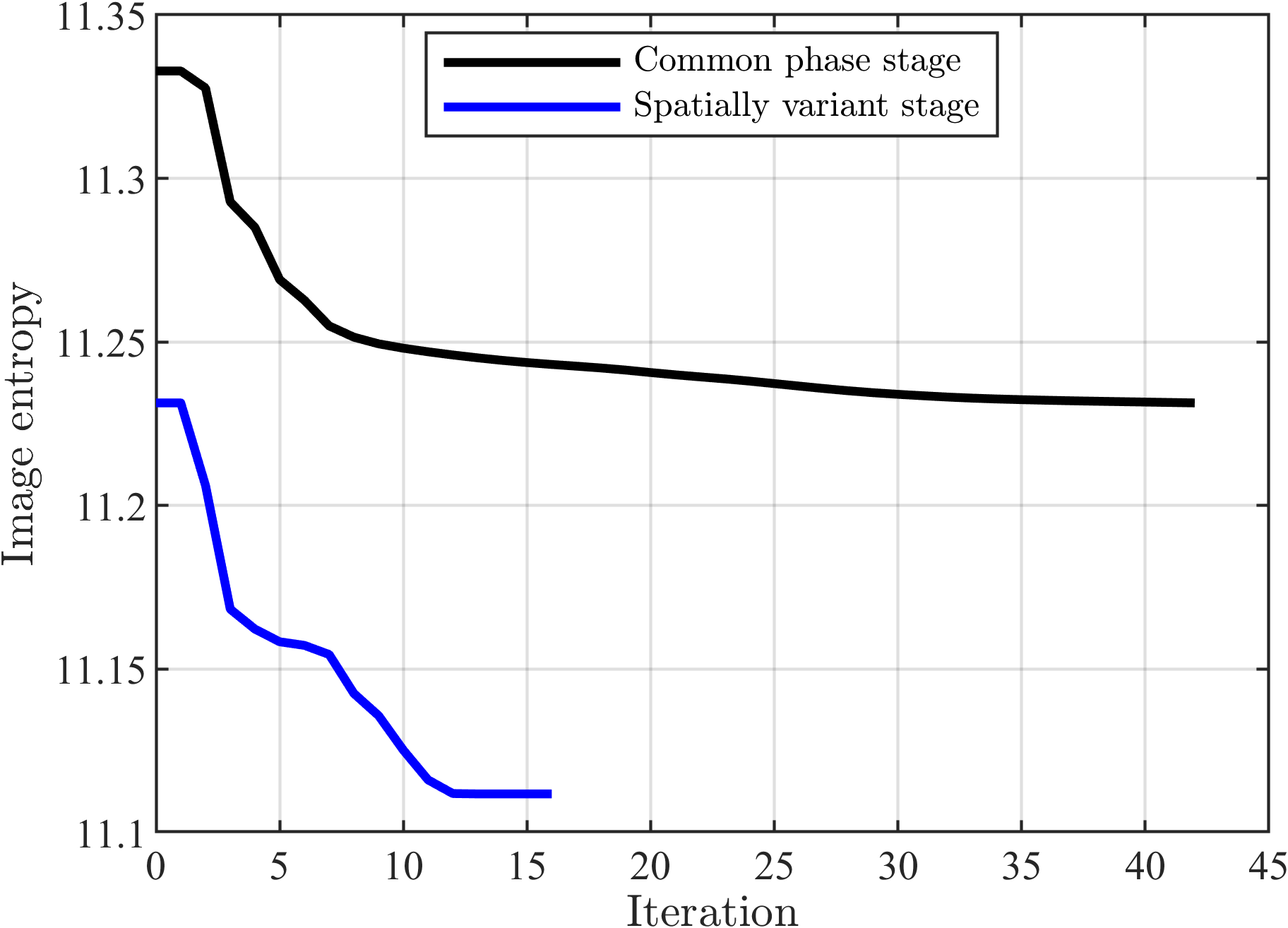}
	\caption{Entropy convergence of the proposed two-stage autofocus framework at an SNR of 10 dB.}
	\label{fig:autofocus_entropy_convergence}
\end{figure}

The entropy histories of the proposed two-stage framework at 10 dB SNR are shown in Fig.~\ref{fig:autofocus_entropy_convergence}. The spatially variant stage takes the output of the common-phase stage as its input and further reduces the entropy. The entropy decreases monotonically in both stages, showing convergence in this experiment.

\subsection{Laboratory Validation}
\begin{figure}[htbp]
	\centering
	\includegraphics[width=1\columnwidth]{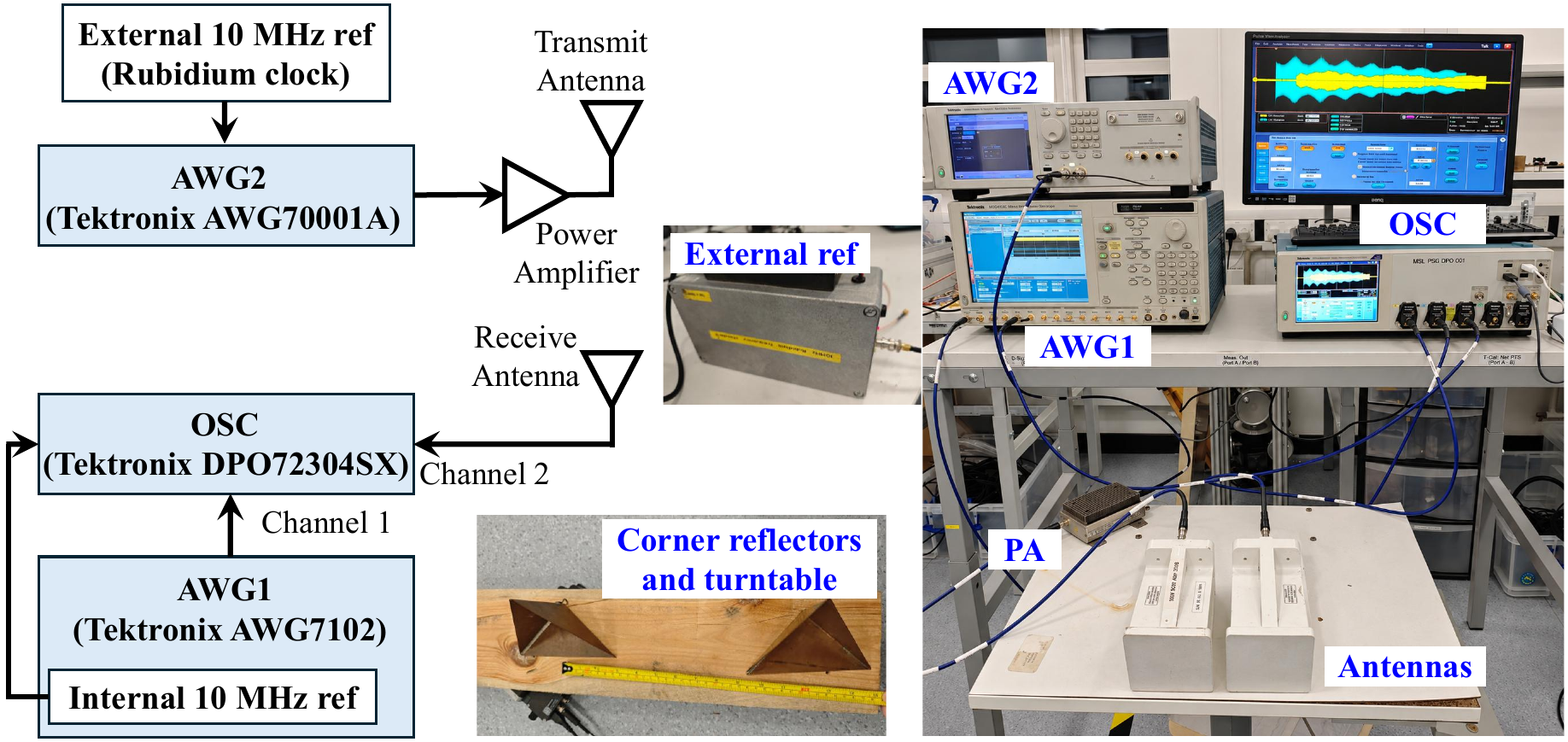}
	\caption{Experimental setup for bistatic imaging in laboratory.}
	\label{fig:experimental_setup}
\end{figure}

A bistatic transceiver link is established in the laboratory to examine the effects of independent clock references on coherent imaging and to evaluate autofocus performance, as shown in Fig.~\ref{fig:experimental_setup}. An arbitrary waveform generator (AWG), denoted as AWG1, generates the reference waveform, which is recorded by the oscilloscope (OSC). AWG1 and the OSC share a common 10 MHz reference from AWG1. At the transmitter side, a second AWG, denoted as AWG2, uses an external 10 MHz Rubidium clock as its reference. Both AWGs are programmed with the same waveform template to generate LFM chirps, with the parameters listed in Table~\ref{tab:experiment_parameters}.

\begin{table}[htbp]
	\centering
	\caption{Key Experimental Parameters.}
	\label{tab:experiment_parameters}
	\renewcommand\arraystretch{1.15}
	\footnotesize
	\begin{tabular}{@{}lll@{}}
		\hline
		\hline
		Parameter & Symbol & Value \\
		\hline
		Carrier frequency & $f_c$ & \SI{8}{GHz} \\
		Bandwidth & $B$ & \SI{2}{GHz} \\
		Chirp duration & $T_p$ & \SI{15}{\micro s} \\
		Pulse repetition frequency & PRF & \SI{100}{Hz} \\
		Coherent processing interval & $T_{\mathrm{CPI}}$ & \SI{12}{s} \\
		Turntable angular velocity & -- & \SI{3}{\degree/s} \\
		Off-center reflector distance & -- & $\approx$ \SI{30}{cm} \\
		\hline
	\end{tabular}
\end{table}

\begin{figure*}[!t]
	\centering
	\subfloat[\label{fig:cable_range_doppler}]{%
		\includegraphics[width=0.27\textwidth]{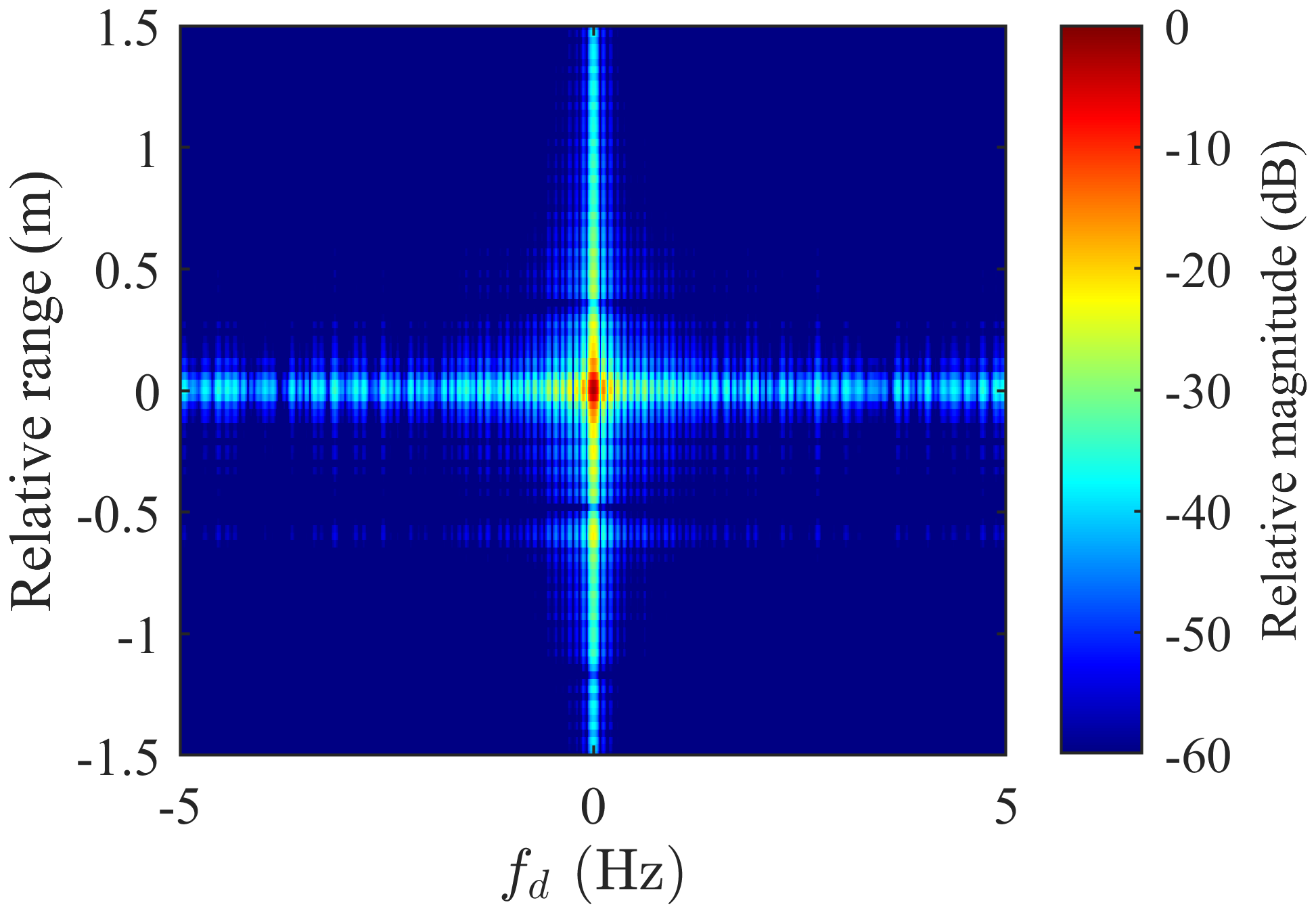}%
	}
	\hspace{0.01\textwidth}
	\subfloat[\label{fig:cable_range_psf}]{%
		\includegraphics[width=0.27\textwidth]{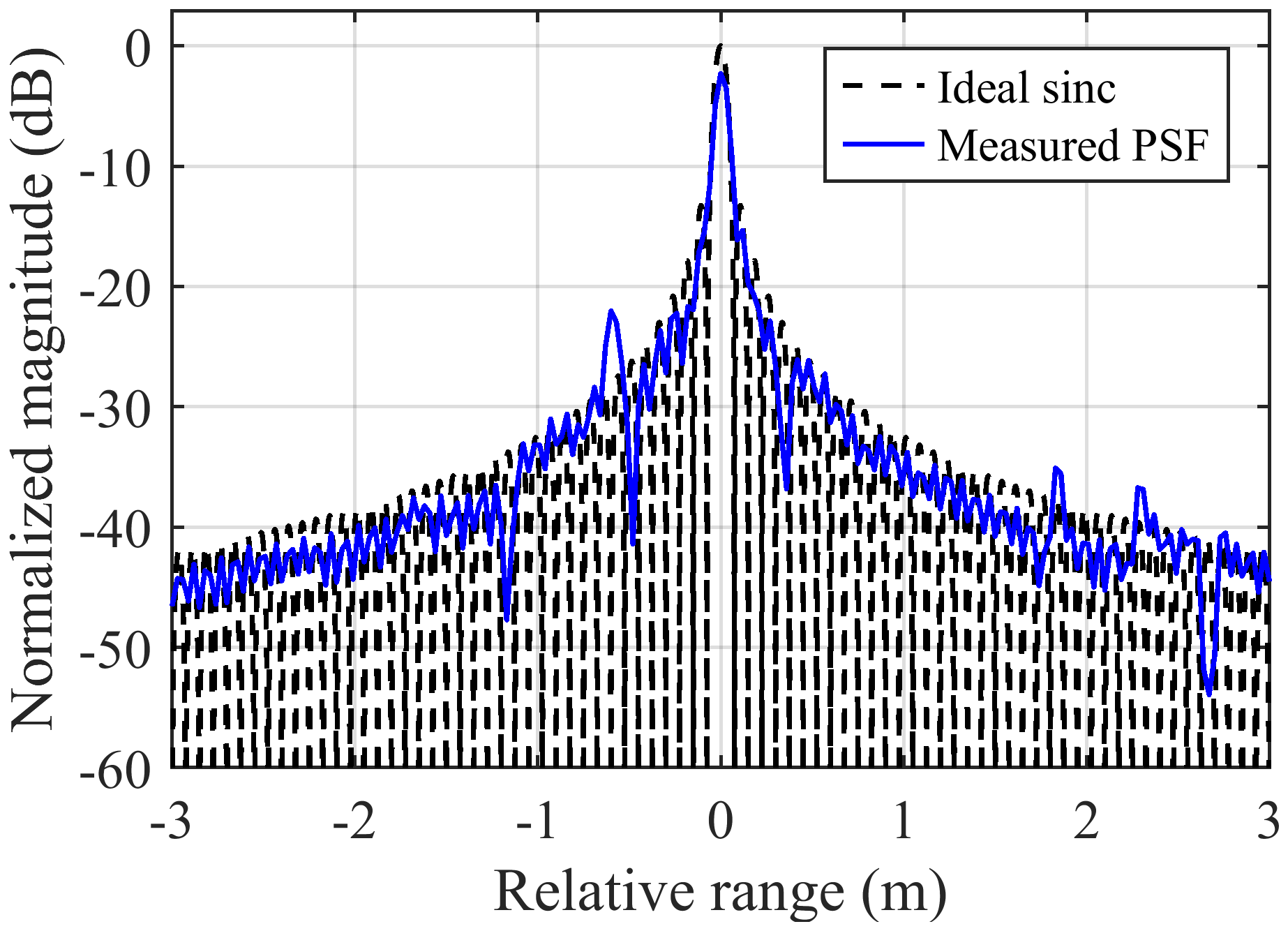}%
	}
	\hspace{0.01\textwidth}
	\subfloat[\label{fig:cable_doppler_psf}]{%
		\includegraphics[width=0.27\textwidth]{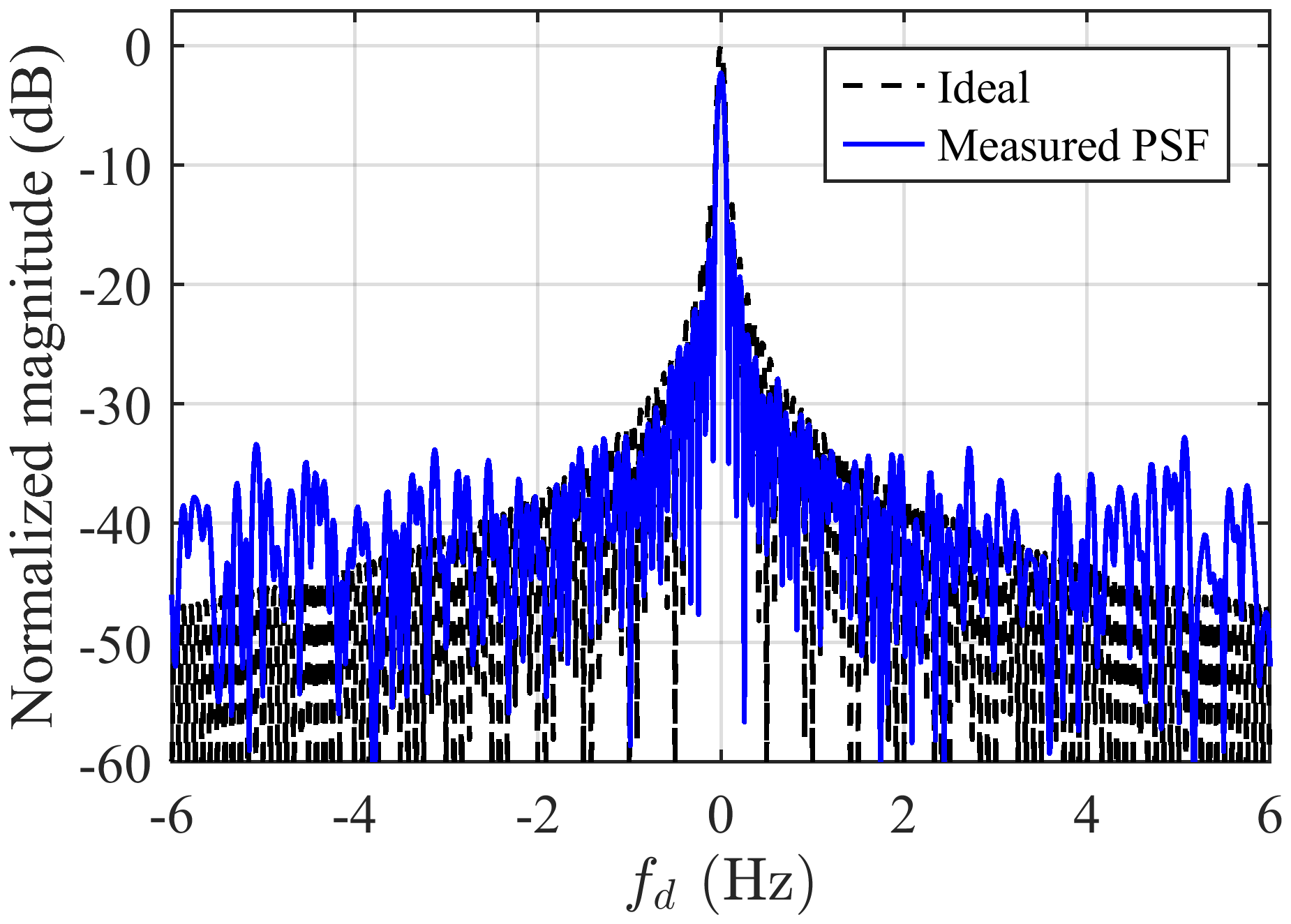}%
	}
	\caption{Range--Doppler response of direct cable connection over a 12 s CPI. (a) Range--Doppler response. (b) Range cut at the zero-Doppler bin. (c) Doppler cut at the peak range bin.}
	\label{fig:cable_rd_response}
\end{figure*}

Before the turntable imaging experiment, the transceiver ports are directly connected through the cable, to exclude the geometric phase introduced by wave propagation and show the impact of clock-induced phase errors. The output signals from AWG1 and AWG2 are directly acquired by the oscilloscope over the CPI in Table~\ref{tab:experiment_parameters}. Pulse-by-pulse matched filtering is then performed between the two recorded LFM waveforms to obtain the range profiles. The resulting range--Doppler response is shown in Fig.~\ref{fig:cable_range_doppler}, together with the range cut at the zero Doppler bin in Fig.~\ref{fig:cable_range_psf}, and Doppler cut at the peak range bin in Fig.~\ref{fig:cable_doppler_psf}. The independent clocks introduce pulse-to-pulse phase variations, resulting in Doppler spectral broadening, elevated sidelobes and reduction in coherent integration gain. Compared with the ideal PSF, the coherent integration loss for measured PSF is \SI{2.30}{dB}, and the integrated sidelobe ratio (ISLR) is \SI{-0.55}{dB}.

\begin{figure*}[!t]
	\centering
	\subfloat[\label{fig:turntable_range_profile}]{%
		\includegraphics[width=0.27\textwidth]{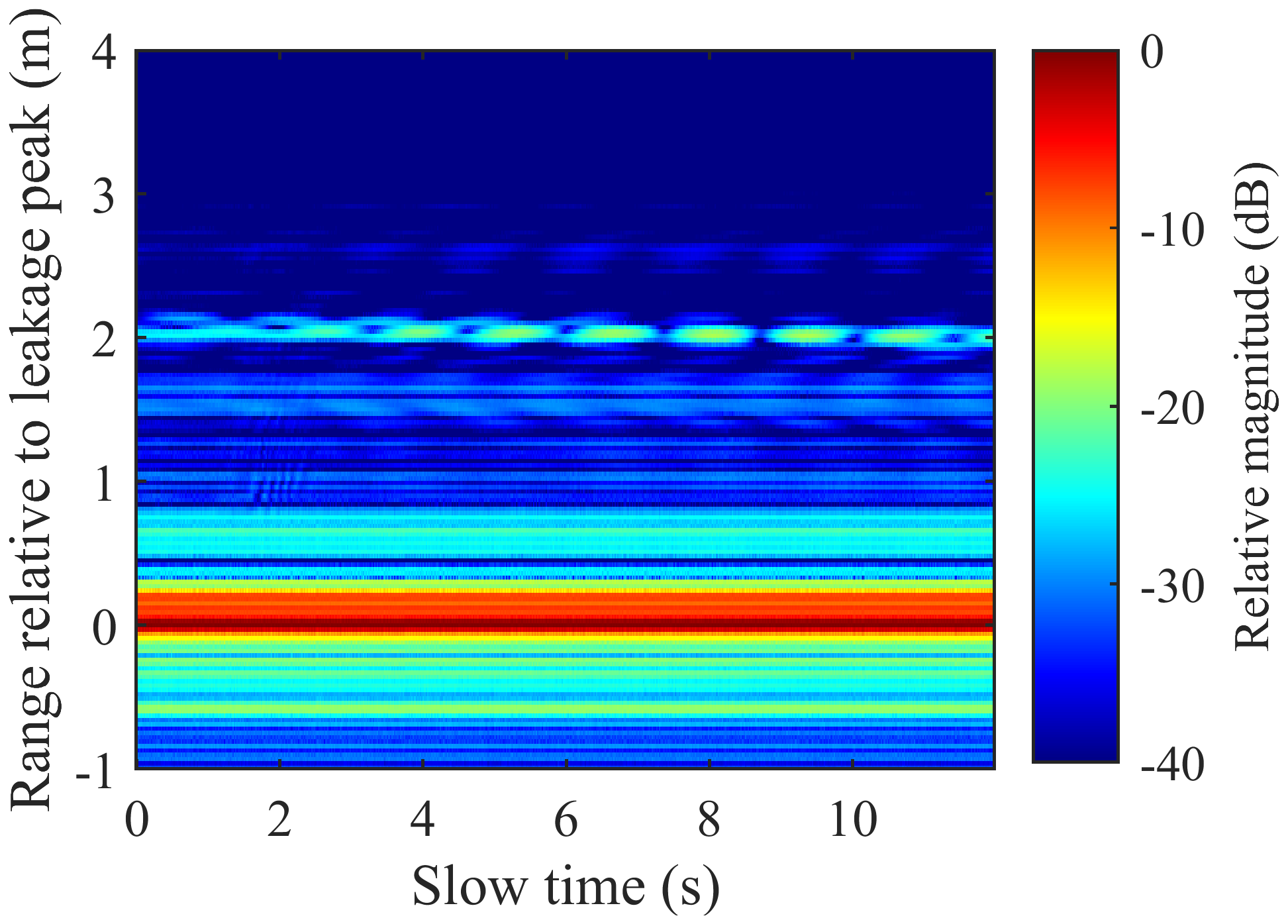}%
	}
	\hspace{0.01\textwidth}
	\subfloat[\label{fig:turntable_range_doppler_raw}]{%
		\includegraphics[width=0.27\textwidth]{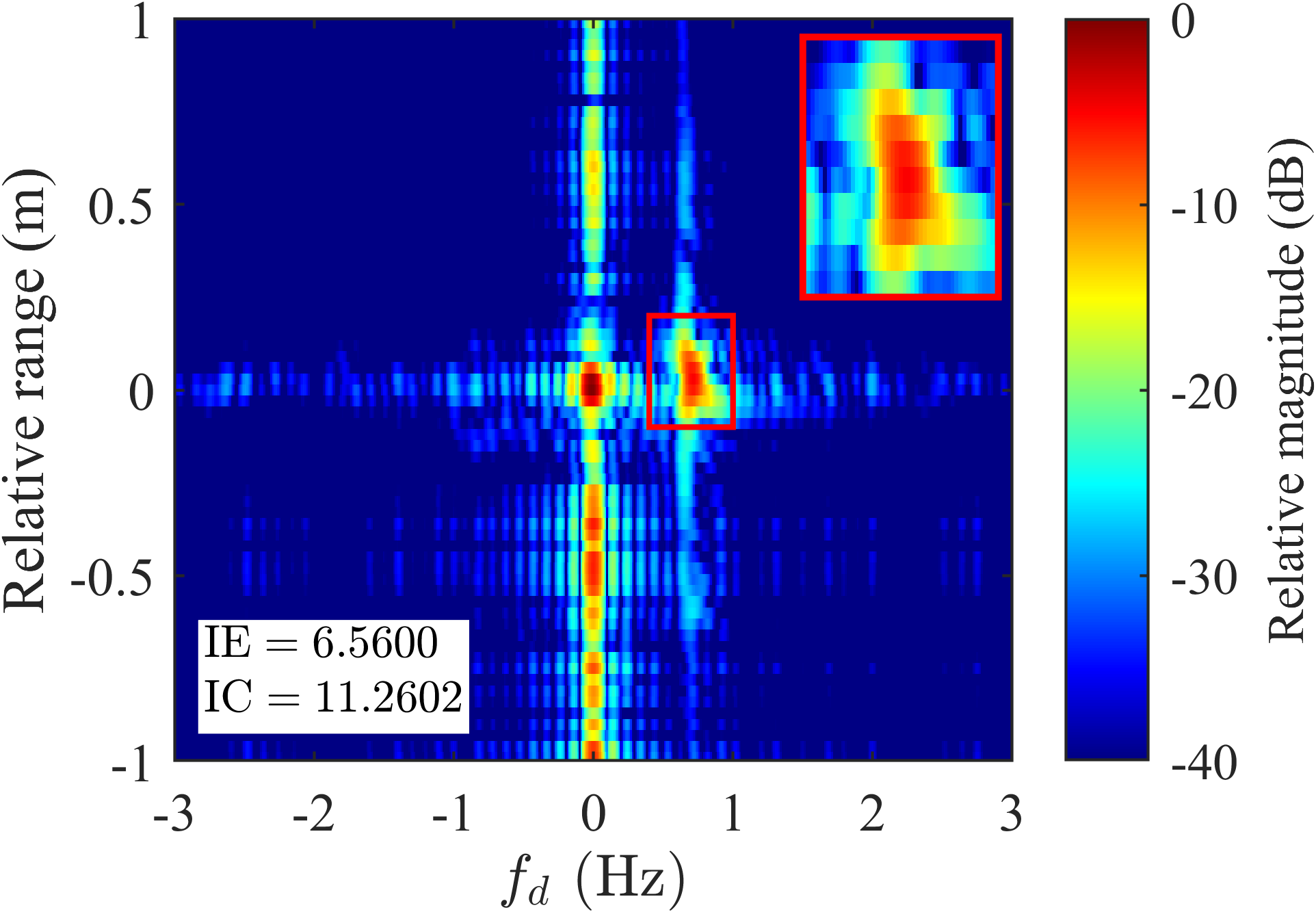}%
	}
	\hspace{0.01\textwidth}
	\subfloat[\label{fig:turntable_range_doppler_focus}]{%
		\includegraphics[width=0.27\textwidth]{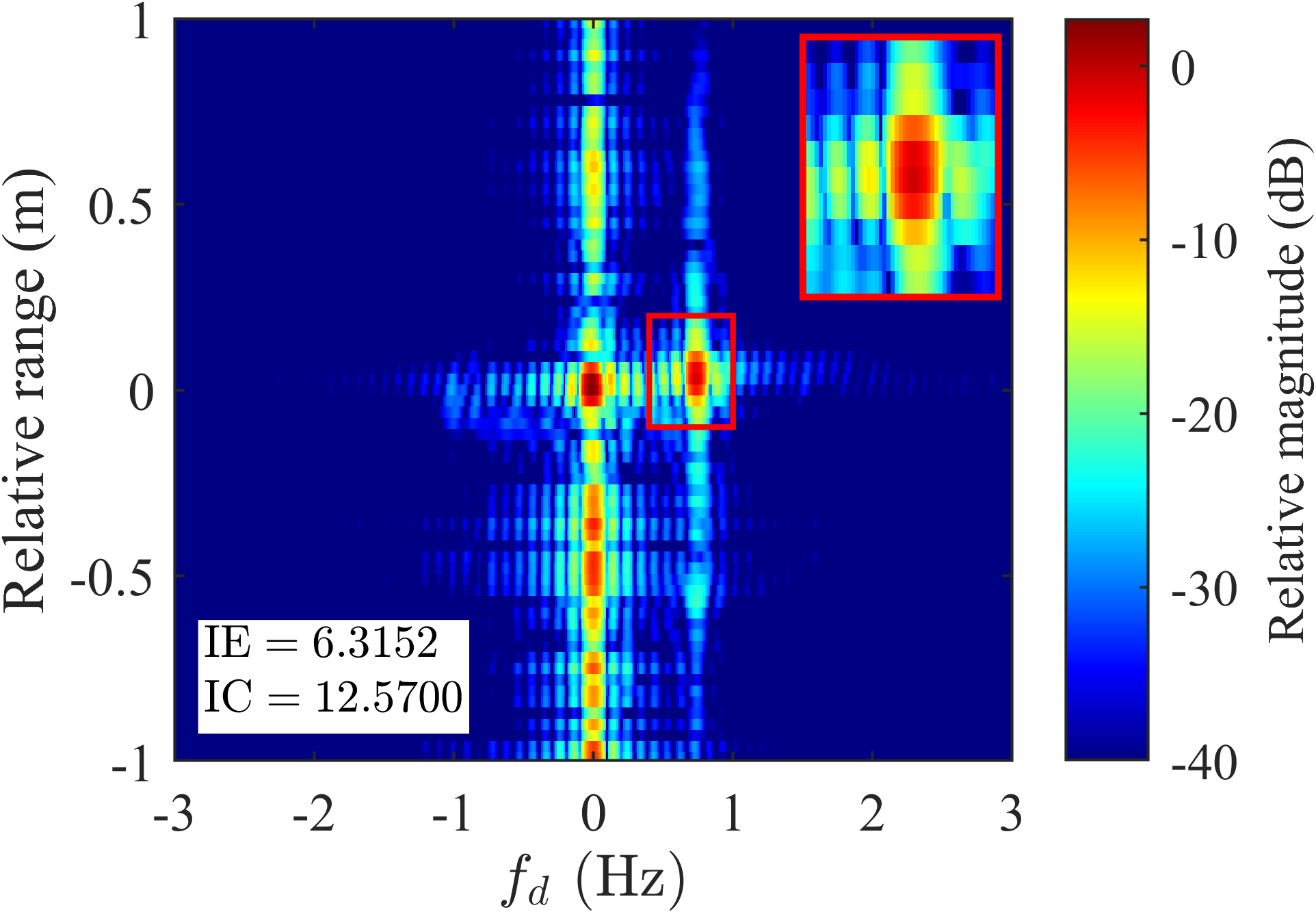}%
	}
	\caption{Turntable imaging results. (a) Range--slow-time response. (b) Range--Doppler image after range centering. (c) Range--Doppler image after autofocus. The insets enlarge the regions marked by the red boxes. The stripe at zero Doppler is caused by the Tx--Rx leakage and stationary clutter.}
	\label{fig:turntable_results}
\end{figure*}

\begin{figure}[htbp]
	\centering
	\subfloat[\label{fig:turntable_cut_range}]{%
		\includegraphics[width=0.46\columnwidth]{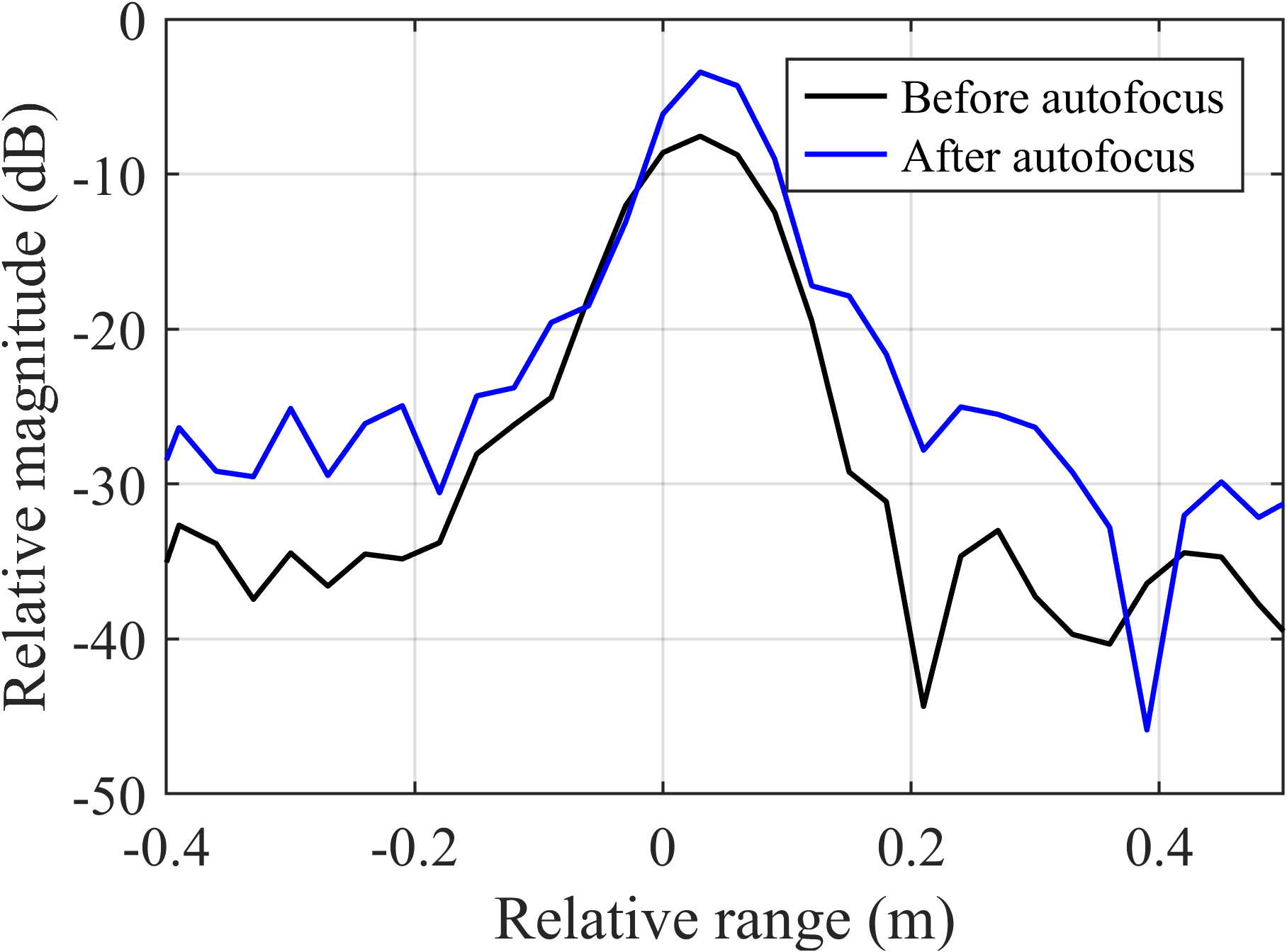}%
	}
	\hspace{0.01\columnwidth}
	\subfloat[\label{fig:turntable_cut_doppler}]{%
		\includegraphics[width=0.46\columnwidth]{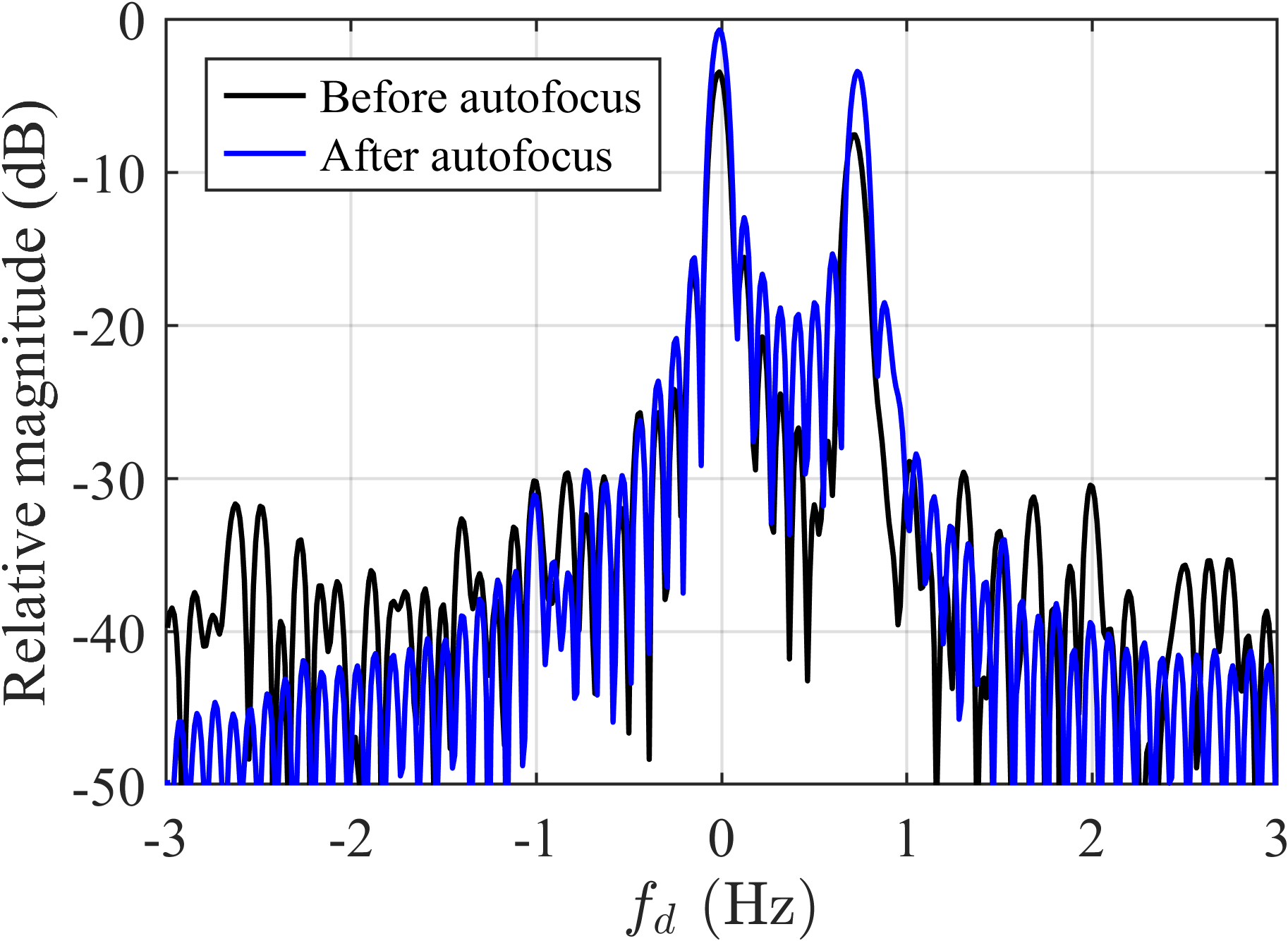}%
	}
	\caption{Cuts through the peak of the off-center corner reflector before and after autofocus. (a) Range cut. (b) Doppler cut.}
	\label{fig:turntable_cuts}
\end{figure}

A turntable imaging experiment is then conducted, in which two corner reflectors are placed at the rotating center and off the center of the turntable, respectively. The range--slow-time response after matched filtering and the range--Doppler images before and after autofocus are shown in Fig.~\ref{fig:turntable_range_profile}, \ref{fig:turntable_range_doppler_raw}, and \ref{fig:turntable_range_doppler_focus}, respectively. The range profile shows strong leakage between the transmit and receive antennas, with a power level far exceeding that of the target echo. The range--Doppler response further reveals that this leakage contaminates the zero-Doppler bin. After autofocus, IE decreases and IC increases over the same range--Doppler region, indicating improved energy concentration. The insets in Fig.~\ref{fig:turntable_range_doppler_raw} and \ref{fig:turntable_range_doppler_focus} enlarge the off-center corner reflector, and the range and Doppler cuts through its peak are shown in Fig.~\ref{fig:turntable_cuts}. After autofocus, the peak magnitude increases by \SI{4.1}{dB}, and the \SI{-3}{dB} mainlobe width decreases from \SI{9.5}{cm} to \SI{7.7}{cm} in range and from \SI{0.097}{Hz} to \SI{0.086}{Hz} in Doppler.

\section{Conclusion}
\label{sec:conclusion}

This paper investigated spaceborne bistatic ISAR imaging under time-varying orbital geometry and independent oscillators, and developed an imaging interval selection and two-stage autofocus framework. The simulations showed that, at the required sub-THz resolution, the candidate imaging intervals require autofocus, and that the proposed framework achieves the best focusing among the compared methods, with the advantage becoming more evident for longer CPIs. They also showed that, for targets dominated by planar structures, part of the elevation-dependent phase is absorbed by the spatially variant quadratic coefficients, which biases the estimated coefficients. Laboratory experiments with independent clock references validated the effectiveness of the proposed autofocus approach under coherence degradation.

Future work will investigate the use of higher-stability onboard oscillators and inter-satellite synchronization links, with particular attention to their effects on residual phase errors and coherent imaging performance.

\end{document}